\documentclass[preprintnumbers,amsmath,amssymb,twocolumn,superscriptaddress]{revtex4}

\usepackage{graphicx}
\usepackage{mathtools}
\usepackage{subfigure}
\usepackage{dcolumn}
\usepackage{bm}
\usepackage{booktabs}
\usepackage{threeparttable}
\usepackage{multirow}
\usepackage{array}
\usepackage{makecell}
\usepackage{enumerate}
\usepackage[colorlinks,
            citecolor=blue,
            anchorcolor=red,
            menucolor=red,
            linkcolor=red,
            filecolor=red,
            runcolor=red,
            urlcolor=blue,
            frenchlinks=red]{hyperref}

\newcommand{\PreserveBackslash}[1]{\let\temp=\\#1\let\\=\temp}
\newcolumntype{C}[1]{>{\PreserveBackslash\centering}p{#1}}
\newcolumntype{R}[1]{>{\PreserveBackslash\raggedleft}p{#1}}
\newcolumntype{L}[1]{>{\PreserveBackslash\raggedright}p{#1}}

\begin{document}

\title{Higgs boson production and Transition form factors in $\gamma^\ast \gamma^\ast$ fusion}

\author{Zhi-Lei Ma}
\email{zlma@ynu.edu.cn}
\affiliation {Department of Physics, Yunnan University, Kunming 650091, China}
\affiliation {Department of Astronomy, Key Laboratory of Astroparticle Physics of Yunnan Province, Yunnan University, Kunming 650091, China}

\author{Hao Liu}
\affiliation {Department of Physics, Yunnan University, Kunming 650091, China}

\author{Li Zhang}
\email{lizhang@ynu.edu.cn}
\affiliation {Department of Astronomy, Key Laboratory of Astroparticle Physics of Yunnan Province, Yunnan University, Kunming 650091, China}

\author{Yong-Liang Yang}
\email{yangyl@qdu.edu.cn}
\affiliation{Centre for Theoretical and Computational Physics, College of Physics, Qingdao University, Qingdao 266071, China}

\author{Ke-Ran Lu}
\affiliation {Department of Physics, Yunnan University, Kunming 650091, China}

\author{Jia-Qing Zhu}
\email{zhujiaqing@ynu.edu.cn (corresponding author)}
\affiliation {Department of Physics, Yunnan University, Kunming 650091, China}

\date{\today}

\begin{abstract}
The Standard Model Higgs boson production through the fusion of two virtual photons in electron-positron collisions is investigated.
We express the top-quark and $W$-boson one-loop contributions to the scattering amplitude in analytical form and derive the differential cross section using exact three-body kinematics.
Analytical results for the two transition form factors $G_1(Q^2, K^2)$ and $G_2(Q^2, K^2)$ for off-shell photons are obtained in terms of the scalar Passarino-Veltman functions.
We present the numerical results of transition form factors and the cross section as functions of $Q^2$ and $K^2$, and compare the resulting $Q^2$ spectrum with the single-virtual prediction.
The study reveals new features that are inaccessible in the single-virtual limit.
\end{abstract}


\maketitle

\section{INTRODUCTION}
\label{Introduction}

During the last years the discovery of Higgs boson with mass about $125~\mathrm{GeV}$ at ATLAS and CMS has provided crucial insight into the mechanism of electroweak symmetry breaking, and has attracted growing attention~\cite{Funatsu:2023jng, ATLAS:2012yve, CMS:2012qbp, ATLAS:2013dos, ATLAS:2013xga, CMS:2012vby}.
For further detailed studies of its properties and the quest for new physics beyond the Standard Model (SM), considerable effort has been made both experimentally and theoretically~\cite{Dawson:2018dcd, ATLAS:2024itc, ATLAS:2024fkg, Bonati:2024sok, CMS:2024phk}.
At hadron colliders, large QCD backgrounds complicate precision measurements of Higgs couplings, particularly in channels with hadronic final states.
Proposed $e^+ e^-$ colliders offer a much cleaner environment and a well-defined initial state.
A central goal of FCC-ee, CLIC, CEPC, and ILC is to determine Higgs couplings from precision measurements of production cross sections and branching fractions.
See Refs.~\cite{Aicheler:2012bya, ILC:2019gyn, CEPCStudyGroup:2023quu, FCC:2018evy} and the references therein.

\begin{figure}
\centering
\includegraphics[width=0.6\columnwidth]{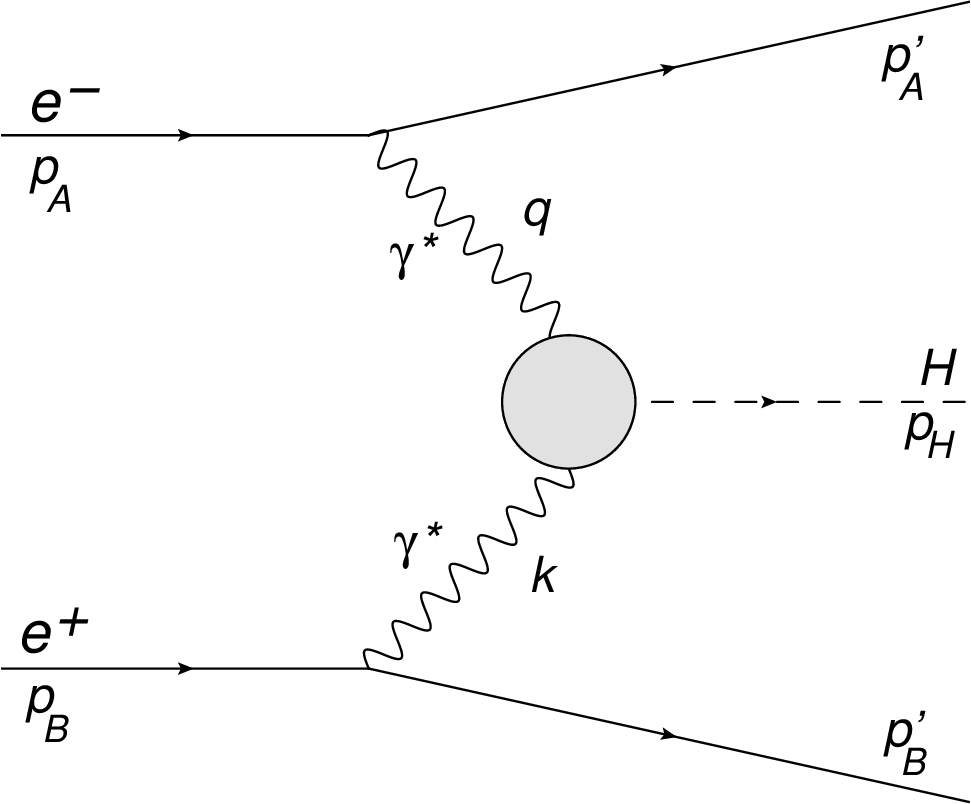}
\caption{$e^- e^+$ two-virtual photons fusion process for the Higgs production.
The initial electrons and positrons emit virtual photons with momenta $q = p_{A} - p_{A}'$ and $k = p_{B} - p_{B}'$, respectively.
And then the photons fuse into a Higgs boson with momentum $p_{H} = q + k$.
Here $p_{i}$ and $p_{i}'$ denote the initial and scattered lepton momenta, respectively.}
\label{fig:epprog}
\end{figure}

At $e^+ e^-$ colliders, interactions between virtual photons are an important source of events.
This offers a unique capability to measure the Higgs production in two-photon fusion, and makes it possible to extract the transition form factors (TFFs) from the differential cross section, one of the most important properties to determine in studying a Higgs boson~\cite{Boyko:2021dml, Berger:2026lnj, Melles:1999xd, Niezurawski:2002jx, Godbole:2002qu, Rizzo:2000kq, Muhlleitner:2005ne}.
In the SM, the coupling of the Higgs to two photons involves loops where any charged fermion or boson with couplings to the Higgs must contribute.
Measurements of the two-photon TFFs would therefore test the SM loop structure and could reveal new physics even at higher mass scales~\cite{Watanabe:2014xaa, Watanabe:2013ria, Uematsu:2013yyv, Tran:2023xzn}.
For example, the two-photon coupling can deviate from SM in the Minimal supersymmetric SM (MSSM), in technicolor models, and in other theories with extended Higgs sectors.
The size of any such deviation could help distinguish among these scenarios for spontaneous symmetry breaking~\cite{Konig:1991um, Gunion:1990Bo, Borden:1993cw, Djouadi:1996pb, Belyaev:2013ida, Matsuzaki:2012vc}.
It would therefore be intriguing to study the properties of the SM Higgs boson through the production process in the two-photon fusion (Fig.~\ref{fig:epprog}), which is just the opposite reaction of the diphoton decay mode.

Previous studies have examined Higgs production via two-photon fusion and calculated the corresponding TFFs at one loop in the SM and in several of its extensions~\cite{Ellis:1975ap, Shifman:2011ri, Ioffe:1976sd, Rizzo:1979mf, Gavela:1981ri, Marciano:2011gm, Resnick:1973vg, Gastmans:2011ks, Gastmans:2011wh, Wu:2016nqf, Huang:2011yf, Donati:2013iya, Shao:2011wx, Christova:2014mea, Kile:2016ipo, Melnikov:2016nvo}.
More recently, Boyko et al.~\cite{Boyko:2021dml} used the CEPC design parameters as a benchmark to estimate the Higgs production rates through two-photon mechanism.
They concluded that the signal could be reliably observed with suitable event-selection cuts.
For the single-virtual process $\gamma^\ast \gamma \rightarrow H$, Watanabe et al.~\cite{Watanabe:2013ria} calculated the top-quark and $W$-boson loop contributions to the TFF as functions of the photon virtuality $Q^2$.
They subsequently derived the one-loop electroweak amplitude for $e^- \gamma \to e^- H$ and assessed the prospects for observing the Higgs signal in the $e^- b \bar{b}$ final state~\cite{Watanabe:2014xaa}.
Authors in Ref.~\cite{Zhu:2015via} studied exclusive Higgs boson production through electromagnetic process in ultra-peripheral $p$-$p$ and Pb-Pb collisions, where the $\gamma^\ast \gamma \rightarrow H$ cross section is convolved with the equivalent photon spectra.
Much of this work treats one or both photons as real, so only one TFF contributes to the physical amplitude.
To the best of our knowledge, Higgs production via $\gamma^\ast \gamma^\ast$ fusion has received comparatively little attention.
Its one-loop amplitude contains two independent TFFs, whose relative importance can be studied through the differential cross section for $e^- e^+ \to e^- e^+ H$.

We therefore study the SM Higgs boson production in $e^- e^+$ collisions using the one-loop amplitude for $\gamma^\ast \gamma^\ast \to H$~(Fig.~\ref{fig:epprog}).
The virtuality of intermediate photons features the two main characteristics of two-photon processes: enhancement of the yield with increasing beam energies and the possibility of investigating a new
type of process with two variable parameters - the virtualities of intermediate photons.
Retaining both photon virtualities allows the momentum dependence of the Higgs-photon vertex and its tensor structures to be investigated beyond the real-photon limit.
Differential distributions in the two virtualities can reveal how these structures affect the cross section, and one could constrain the relative contributions of these TFFs to Higgs production.

The rest of the paper is organized as follows.
In Sec.~\ref{Gen_form}, we present the one-loop diagrams for $\gamma^\ast \gamma^\ast \to H$ and evaluate the top-quark and $W$-boson loop contributions to the amplitude analytically in unitary gauge.
We then derive the differential cross section for $e^- e^+ \to e^- e^+ H$ using the exact three-body phase space.
In Sec.~\ref{transition ffs}, we introduce the TFFs $G_1$ and $G_2$ and check the limits in which one or both photons are on shell.
The differential cross section for the competing $Z^\ast \gamma^\ast$ fusion channel is also obtained.
In Sec.~\ref{Numerical results}, we examine the dependence of TFFs on $Q^2$ and $K^2$ and assess their relative contributions to the cross section.
We test the single-virtual approximation for the $Q^2$ spectrum and compare the differential and total cross sections for the two fusion channels.
We summarize the paper in Sec.~\ref{Summary and conclusions}.
For completeness we add three Appendices where the Feynman rules we use are enumerated in Appendix~\ref{Feynman_rules}, the analytical expressions of the relevant scalar Passarino-Veltman integrals are given in Appendix~\ref{PV-Integral} and the coefficients entering the $W$-loop contributions are given in Appendix~\ref{Coffs_W}.

\section{General formalism}
\label{Gen_form}

We analyze $e^- e^+ \to e^- e^+ H$ via the subprocess $\gamma^\ast \gamma^\ast \to H$ in the SM.
The relevant Feynman diagrams for this subprocess first arise at one loop in the electroweak interaction.
We calculate the charged fermion loops and $W$-boson loops in unitary gauge by using dimensional regularization which preserves electromagnetic gauge invariance.
In the unitary gauge, charged Goldstone bosons and ghosts do not appear in the loop diagrams.
Appendix~\ref{Feynman_rules} lists the $W$- and $Z$-boson propagators in this gauge and the Feynman rules for the relevant three- and four-point vertices.

We set $p_{A}^2 = p_{A}'^2=p_{B}^2=p_{B}'^2=m_{e}^2$, the virtual photons carry momenta $q = p_{A}-p_{A}'$ and $k = p_{B}-p_{B}'$, so momentum conservation gives $p_{H}= q + k$.
The relevant kinematic invariants are
\begin{align}\label{para}
q^2   &= - Q^2 < 0,\qquad k^2 = - K^2 < 0,\displaybreak[0]\\
s     &= (p_A + p_B)^2 = 2 m_e^2 + 2 p_A \cdot p_B,\displaybreak[0]\\
s_{0} &= (q + k)^2 = - Q^2 - K^2 + 2 q \cdot k = m_H^2.\displaybreak[0]
\end{align}
Here $m_H$ is the Higgs boson mass.

\subsection{One-loop amplitude for $\gamma^\ast \gamma^\ast \to H$}
\label{formalism}

\begin{figure}[htbp]
\centering
\includegraphics[width=0.235\textwidth]{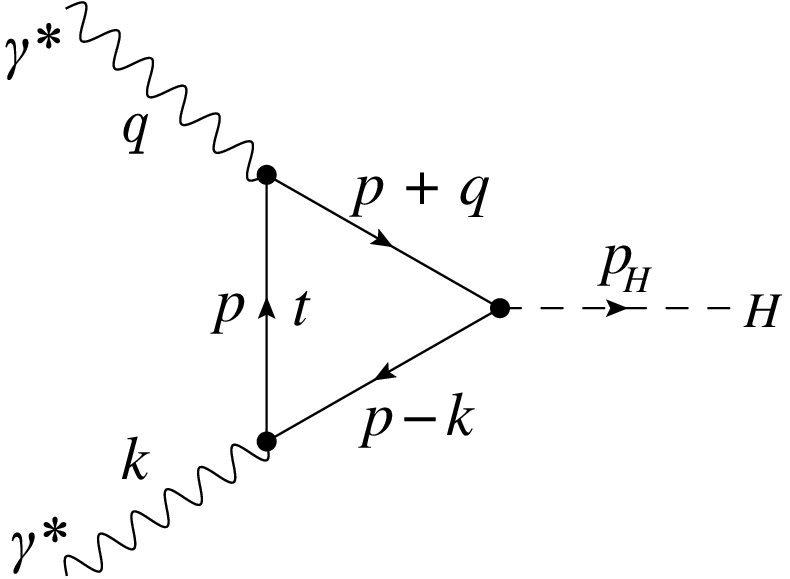}
\includegraphics[width=0.235\textwidth]{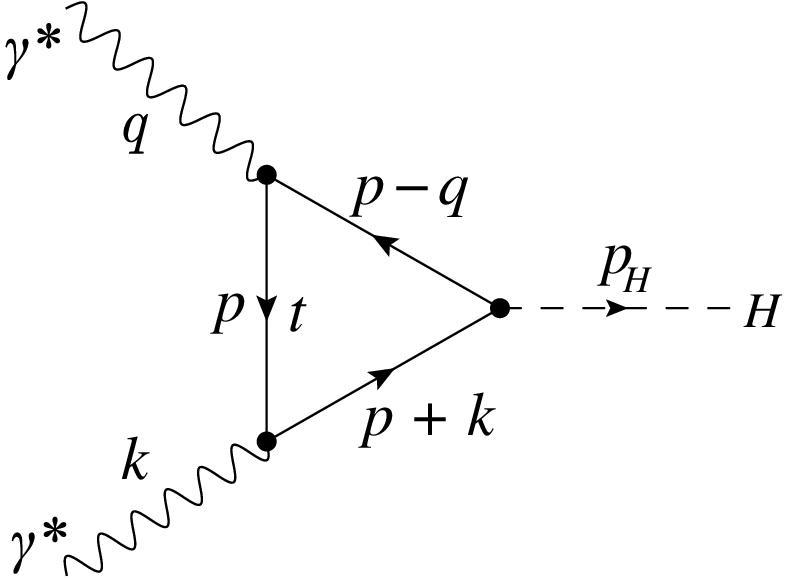}
\caption{$\gamma^*\gamma^*$ fusion diagrams: top-quark loop contributions.}
\label{fig:feyn_top}
\end{figure}

\begin{figure*}[htbp]
\centering
\includegraphics[width=0.3\textwidth]{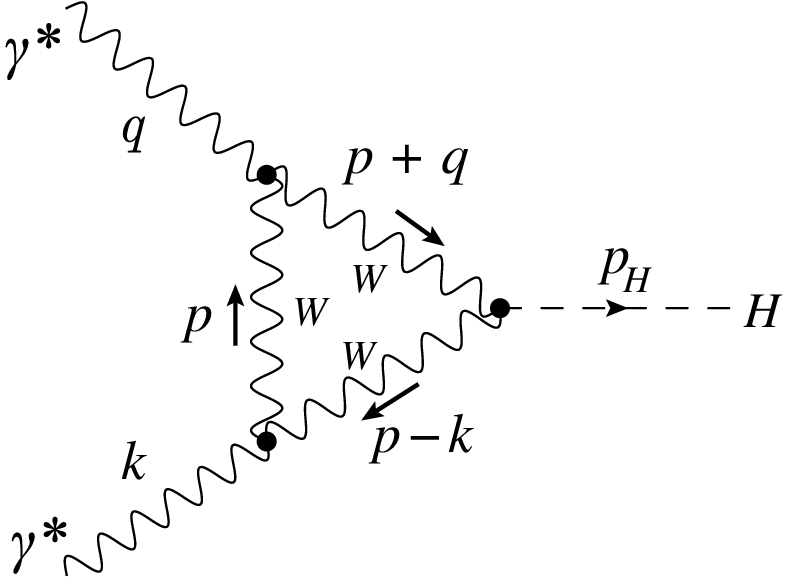}
\includegraphics[width=0.3\textwidth]{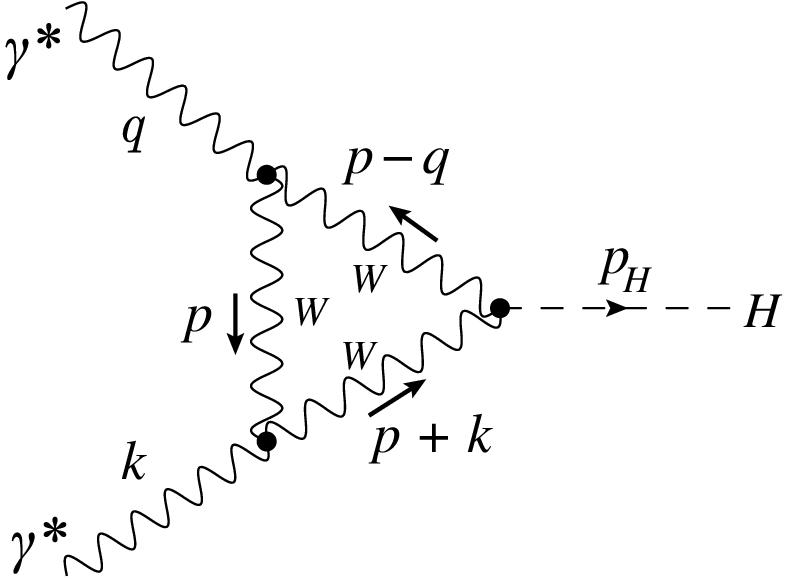}
\includegraphics[width=0.3\textwidth]{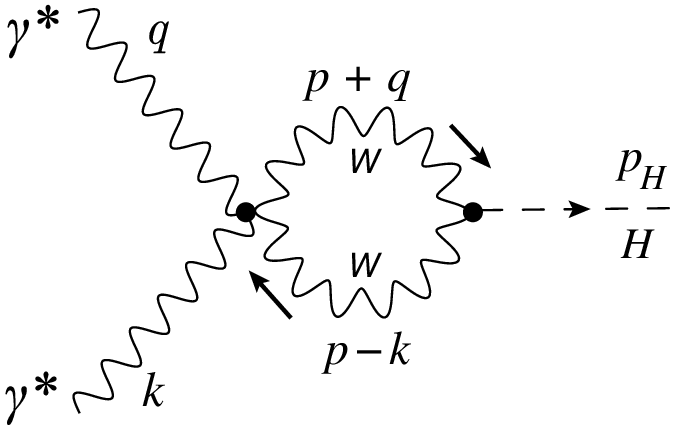}
\caption{$\gamma^*\gamma^*$ fusion diagrams: $W$-boson loop contributions.}
\label{fig:feyn_W}
\end{figure*}

We retain the full dependence on both photon virtualities in evaluating the one-loop SM amplitude for $\gamma^\ast \gamma^\ast \to H$.
In unitary gauge, only charged-fermion loops and $W$-boson loops contribute to this amplitude.
Since the couplings of the Higgs boson to fermions are proportional to its mass $m_f$, the contributions from leptons and light-flavour ($u, d, s, c$ and $b$) quarks can be neglected.
We only consider the top-quark for charged fermion triangle-loop diagrams shown in Fig.~\ref{fig:feyn_top}.
And the contribution of the W-boson loop diagrams in unitary gauge is shown in Fig.~\ref{fig:feyn_W}.

The transition amplitude for $\gamma^\ast \gamma^\ast\rightarrow H$ extracted from the process in Fig.~\ref{fig:epprog} is
\begin{align}\label{Mrr}
M \equiv \langle H|T| \gamma^\ast(q) \gamma^\ast(k)\rangle = \epsilon_{\mu}(q) \epsilon_{\nu}(k)\mathcal{A}^{\mu \nu}(q, k),\displaybreak[0]
\end{align}
where $\epsilon_{\mu}(q)$ and $\epsilon_{\nu}(k)$ are the polarization vectors of the incident virtual photons.
Given the constraints of electromagnetic Ward identities and the conservation of the external leptonic currents, the tensor $\mathcal{A}^{\mu \nu}(q, k)$ can then be decomposed as
\begin{align}\label{ampli_rr}
&\mathcal A^{\mu\nu}(q,k)\displaybreak[0]\nonumber\\
\!\!\!\! =&\frac{e^2 g}{16 \pi^2}\left[F_1 (m^2, Q^2, K^2) \mathcal T_1^{\mu \nu} + F_2 (m^2, Q^2, K^2) \mathcal T_2^{\mu \nu}\right],\displaybreak[0]
\end{align}
where $e$ and $g$ are the electromagnetic and weak gauge couplings, respectively.
The intermediate particle mass in the loop is collectively denoted by $m$.
The tensor structures $\mathcal{T}_1^{\mu \nu}$ and $\mathcal{T}_2^{\mu \nu}$ are given by
\begin{align}\label{tensor1}
\mathcal{T}_1^{\mu\nu} &= g^{\mu\nu} - \frac{k^\mu q^\nu}{q \cdot k},\displaybreak[0]\nonumber\\
\mathcal{T}_2^{\mu\nu} &= \frac{(Q^2 k^\mu + q \cdot k q^\mu)(K^2 q^\nu + q \cdot k k^\nu)}{q \cdot k [(q \cdot k)^2 - Q^2 K^2]}.\displaybreak[0]
\end{align}
If we take the photon emitted from $B$ to be on shell ($K^2 = 0$), the contribution of the second term in Eq.~\eqref{ampli_rr} vanishes because $\mathcal T_2^{\mu \nu} \epsilon_{\nu}(k)|_{K^2 = 0} = 0$, and the transition amplitude in Eq.~\eqref{Mrr} reduces to
\begin{align}\label{appF-single-vertex}
\left.M \right|_{K^2 = 0}
=\frac{e^2 g}{16 \pi^2} F_1 (m^2, Q^2, 0) \mathcal T_1^{\mu \nu} \epsilon_{\mu}(q) \epsilon_{\nu}(k),\displaybreak[0]
\end{align}
which agrees with the amplitude for $\gamma^\ast \gamma \rightarrow H$ in Ref.~\cite{Watanabe:2013ria}.

We define the currents as $J_{A\mu} = \bar{u}(A')\gamma_\mu u(A)$ and $J_{B\nu} = \bar{v}(B)\gamma_\nu v(B')$.
Making full use of FeynCalc and LoopTools~\cite{feyncalc, Patel:2015tea}, we write the gauge-invariant scattering amplitude for the two-photon fusion channel shown in Fig.~\ref{fig:epprog} as
\begin{align}\label{comp_amp}
\!\!\!\!\mathcal M_{\gamma^\ast\gamma^\ast}
&= e^2J_{A\mu}\frac{1}{Q^2}J_{B\nu}\frac{1}{K^2}\mathcal A^{\mu \nu}(q, k)\displaybreak[0]\nonumber\\
&= \left(\frac{e^4 g}{16 \pi^2}\right)J_{A\mu}\frac{1}{Q^2}J_{B\nu}\frac{1}{K^2}\left[F_1 \mathcal T_1^{\mu \nu} + F_2 \mathcal T_2^{\mu \nu}\right],\displaybreak[0]
\end{align}
with
\begin{align}
\label{F1}
F_1 =& \frac{2 m_t^2}{m_W} N_c Q_t^2 S_1^{(t)}(m_{t}^2, m_{H}^2, Q^2,K^2)\displaybreak[0]\nonumber\\
     &- m_W S_1^{(W)}(m_{W}^2, m_{H}^2, Q^2, K^2),\displaybreak[0]\\
\displaybreak[0]\nonumber\\
\label{F2}
F_2 =& \frac{2 m_t^2}{m_W} N_c Q_t^2 S_2^{(t)}(m_{t}^2, m_{H}^2, Q^2,K^2)\displaybreak[0]\nonumber\\
     &- m_W S_2^{(W)}(m_{W}^2, m_{H}^2, Q^2, K^2),\displaybreak[0]
\end{align}
where $N_c = 3$ and $Q_t = \frac{2}{3}$.
The functions $S_i^{(t)}$ and $S_i^{(W)}$ denote the top-quark and $W$-boson loop functions, respectively.
Their analytical expressions are given in terms of scalar Passarino-Veltman functions~\cite{Passarino:1978jh}.
The contributions $S_i^{(t)}$ from the top-quark loop diagrams in Fig.~\ref{fig:feyn_top} are given by
\begin{widetext}
\begin{align}
\label{S1t}
S_1^{(t)}(m_{t}^2,m_{H}^2,Q^2,K^2)
= &2 + \frac{2 Q^2 \left(K^2 - Q^2 - m_H^2\right)}{\lambda(m_H^2, Q^2, K^2)}\left[B_0\left(m_H^2; m_t^2, m_t^2\right)-B_0\left(-Q^2; m_t^2, m_t^2\right)\right]\displaybreak[0]\nonumber\\
  &+ \frac{2 K^2 \left(Q^2 - K^2 - m_H^2\right)}{\lambda(m_H^2, Q^2, K^2)}\left[B_0\left(m_H^2; m_t^2, m_t^2\right)-B_0\left(-K^2; m_t^2, m_t^2\right)\right]\displaybreak[0]\nonumber\\
  &+ \left[4 m_t^2 - Q^2 - K^2 - m_H^2 + \frac{4 m_H^2 Q^2 K^2}{\lambda(m_H^2, Q^2, K^2)}\right]C_0\left(m_H^2, -Q^2, -K^2; m_t^2, m_t^2, m_t^2\right),\displaybreak[0]\\
\displaybreak[0]\nonumber\\
\label{S2t}
S_2^{(t)}(m_{t}^2,m_{H}^2,Q^2,K^2)
= & -2 - \frac{2 \left[ m_H^4 + m_H^2(2 K^2 - Q^2) + K^2 (K^2 + Q^2) - 2 Q^4\right]}{\lambda(m_H^2, Q^2, K^2)}\left[ B_0(m_H^2; m_t^2, m_t^2) - B_0(-Q^2; m_t^2, m_t^2)\right]\displaybreak[0]\nonumber\\
  &- \frac{2 \left[ m_H^4 + m_H^2(2 Q^2 - K^2) + Q^2 (Q^2 + K^2) - 2 K^4\right]}{\lambda(m_H^2, Q^2, K^2)}\left[ B_0(m_H^2; m_t^2, m_t^2) - B_0(-K^2; m_t^2, m_t^2) \right]\displaybreak[0]\nonumber\\
  &- \left[m_H^2 - Q^2 - K^2 + 4 m_t^2 + \frac{12 m_H^2 Q^2 K^2}{\lambda(m_H^2, Q^2, K^2)} \right]C_0(m_H^2, -Q^2, -K^2; m_t^2, m_t^2, m_t^2).\displaybreak[0]
\end{align}

The contributions $S_i^{(W)}$ from the $W$-boson loop diagrams in Fig.~\ref{fig:feyn_W} are given by
\begin{align}
\label{S1W}
S_1^{(W)}(m_{W}^2, m_{H}^2, Q^2, K^2)
= & \frac{N_0^{(1)}}{36 m_W^6} + \frac{Q^2 K^2(3 m_H^2 + 14 m_W^2 - Q^2 - K^2)}{12 m_W^6}\ln\frac{\mu^2}{m_W^2}\displaybreak[0]\nonumber\\
  &- \frac{N_1^{(1)}}{12 m_W^6\lambda(m_H^2, Q^2, K^2)}[B_0(-Q^2; m_W^2, m_W^2) - B_0(0; m_W^2, m_W^2)]\displaybreak[0]\nonumber\\
  &+ \frac{N_2^{(1)}}{12 m_W^6\lambda(m_H^2, Q^2, K^2)}[B_0(-K^2; m_W^2, m_W^2) - B_0(0; m_W^2, m_W^2)]\displaybreak[0]\nonumber\\
  &+ \frac{N_h^{(1)}}{4 m_W^6\lambda(m_H^2, Q^2, K^2)}[B_0(m_H^2; m_W^2, m_W^2) - B_0(0; m_W^2, m_W^2)]\displaybreak[0]\nonumber\\
  &+ \frac{N_C^{(1)}}{2 m_W^6\lambda(m_H^2, Q^2, K^2)}C_0(m_H^2, -Q^2, -K^2; m_W^2, m_W^2, m_W^2),\displaybreak[0]\\
\displaybreak[0]\nonumber\\
\label{S2W}
S_2^{(W)}(m_{W}^2, m_{H}^2, Q^2, K^2)
= &- \frac{N_0^{(2)}}{72 m_W^6} + \frac{\lambda(m_H^2, Q^2, K^2)(3 m_H^2 + 14 m_W^2 - Q^2 - K^2)}{48 m_W^6} \ln\frac{\mu^2}{m_W^2}\displaybreak[0]\nonumber\\
  &+ \frac{N_1^{(2)}}{48 m_W^6Q^2\lambda(m_H^2, Q^2, K^2)}[B_0(-Q^2; m_W^2, m_W^2) - B_0(0; m_W^2, m_W^2)]\displaybreak[0]\nonumber\\
  &+ \frac{N_2^{(2)}}{48 m_W^6K^2\lambda(m_H^2, Q^2, K^2)}[B_0(-K^2; m_W^2, m_W^2) - B_0(0; m_W^2, m_W^2)]\displaybreak[0]\nonumber\\
  &- \frac{N_h^{(2)}}{16 m_W^6\lambda(m_H^2, Q^2, K^2)}[B_0(m_H^2; m_W^2, m_W^2) - B_0(0; m_W^2, m_W^2)]\displaybreak[0]\nonumber\\
  &- \frac{N_C^{(2)}}{8 m_W^6\lambda(m_H^2, Q^2, K^2)}C_0\left(m_H^2, -Q^2, -K^2; m_W^2, m_W^2, m_W^2\right),\displaybreak[0]
\end{align}
\end{widetext}
where $m_{t}$ and $m_{W}$ are the top-quark and $W$-boson masses, respectively.
$\lambda(m_H^2, Q^2, K^2) = m_H^4 + 2 m_H^2 (Q^2 + K^2) + (K^2 - Q^2)^2$ is the K\"{a}ll\'{e}n function.
The explicit expressions for the relevant scalar two-point integrals $B_{0}$ and three-point integrals $C_{0}$ are given in Appendix~\ref{PV-Integral}.
The detailed expressions for the coefficients entering the W-boson loop contributions $S_{1}^{(W)}$ and $S_{2}^{(W)}$ are listed in Appendix~\ref{Coffs_W}.
The ultraviolet poles cancel in each difference of $B_{0}$ functions in Eqs.~\eqref{S1t}-\eqref{S2W}.
In the single-virtual limit ($Q^2 \to 0$ or $K^2 \to 0$), the term proportional to $F_{2}$ vanishes upon contraction with the polarization vector of the on-shell photon.
The form factor $F_{1}$ in Eq.~\eqref{F1} and the loop functions $S_1^{(t)}$ and $S_1^{(W)}$ then reduce to the corresponding expressions for $\gamma^\ast \gamma$ fusion in $e^- \gamma \to e^- H$ given in Ref.~\cite{Watanabe:2014xaa}.

\subsection{Differential cross section}
\label{Diff_CS}

The differential cross section for Higgs boson production via the two-photon fusion process shown in Fig.~\ref{fig:epprog} can be calculated from the convolution of the amplitudes for virtual-photon emission by the incident electron (positron) with the transition amplitude for $\gamma^\ast \gamma^\ast \to H$.
This gives
\begin{align}\label{dsigmatotaldPS3}
&\mathrm d\sigma_{AB}^{\gamma^\ast\gamma^\ast\to H}\displaybreak[0]\nonumber\\
&= \frac{1}{4 I_{AB}} \left[\frac{e^2}{Q^2} \frac{e^2}{K^2} \rho_A^{\mu\nu}(q) \rho_B^{\rho\sigma}(k) \mathcal{M}_{\mu\rho; \nu\sigma}(q, k)\right]\mathrm{dPS}_3,\displaybreak[0]
\end{align}
where the Lorentz-invariant flux factor is $I_{AB} = \sqrt{(p_A \cdot p_B)^2 - m_e^4} = \sqrt{s (s -4 m_e^2)}/2$.
The density matrices $\rho^{\mu\nu}_{i}$ for the unpolarized leptonic currents are calculated within QED,
\begin{align}\label{rhoAB}
\rho_A^{\mu\nu} &= \frac{L_A^{\mu\nu}}{Q^2} = - \left(g^{\mu\nu} - \frac{q^\mu  q^\nu}{q^2}\right) - \frac{(2 p_A^\mu - q^\mu)(2 p_A^\nu - q^\nu)}{q^2},\displaybreak[0]\nonumber\\
\rho_B^{\mu\nu} &= \frac{L_B^{\mu\nu}}{K^2} = - \left(g^{\mu\nu} - \frac{k^\mu  k^\nu}{k^2}\right) - \frac{(2 p_B^\mu - k^\mu)(2 p_B^\nu - k^\nu)}{k^2},\displaybreak[0]
\end{align}	
where $L_i^{\mu\nu}$ is the conventionally defined leptonic tensor, which includes the initial lepton spin averaging factor of $1/2$.
We define the tensor entering the differential cross section as $\mathcal{M}_{\mu\rho; \nu\sigma}(q, k) \equiv \mathcal{A}_{\mu\rho}^{\ast}(q, k) \mathcal{A}_{\nu\sigma}(q, k)$.
Using Eq.~\eqref{ampli_rr}, we obtain
\begin{align}\label{amp_squared}
&\mathcal{M}_{\mu\rho;\nu\sigma}(q, k)\displaybreak[0]\nonumber\\
= &\left(\frac{e^2 g}{16\pi^2}\right)^2 \big(|F_1|^2 \mathcal T_{1, \mu\rho} \mathcal T_{1,\nu\sigma} + F_1^\ast F_2 \mathcal T_{1, \mu\rho} \mathcal T_{2, \nu\sigma}\displaybreak[0]\nonumber\\
  &+ F_2^\ast F_1 \mathcal T_{2, \mu\rho} \mathcal T_{1, \nu\sigma} + |F_2|^2 \mathcal T_{2, \mu\rho} \mathcal T_{2, \nu\sigma}\big).\displaybreak[0]
\end{align}

We employ the shorthand $\mathrm{dPS}_3$ for the Lorentz-invariant phase-space element, defined by
\begin{align}
&\mathrm{dPS}_3 =\displaybreak[0]\nonumber\\
&\frac{\mathrm d^3 p_A'}{(2 \pi)^3 2 E_{A'}} \frac{\mathrm d^3 p_B'}{(2 \pi)^3 2 E_{B'}} \frac{\mathrm d^3 p_H}{(2 \pi)^3 2 E_H} (2 \pi)^4 \delta^{(4)}(q + k - p_H).\displaybreak[0]
\end{align}	
To study the dependence of the cross section on $Q^2$ and $K^2$, we further rewrite the three-body phase space element as
\begin{align}\label{dPS3}
d\mathrm{PS}_3 =
&\frac{1}{8 (2 \pi)^4} \left(\frac{p_A \cdot p_B}{I_{AB}}\right)^2 \mathrm{d}y \mathrm{d}Q^2 \mathrm{d}z \mathrm{d}K^2\displaybreak[0]\nonumber\\
&\times \Theta(q_T^2) \Theta(k_T^2) \Theta(p_{H}^0) \frac{\Theta(\Delta_\varphi)}{\sqrt{\Delta_\varphi}},\displaybreak[0]
\end{align}	
where $y = (q \cdot p_{B})/(p_{A} \cdot p_{B})$ and $z = (k \cdot p_{A})/(p_{A} \cdot p_{B})$ (which measures the relative energy loss of $A$ or $B$ in lab-system).
We define $\Delta_\varphi \equiv 4q_T^2 k_T^2 - C^2$, with the squared transverse momenta $q^2_T$ and $k^2_T$ given by
\begin{align}\label{qt2kt2define}
q_T^2 =& Q^2 - \frac{m_e^2 Q^4 + (s - 2 m_e^2)^2 y (Q^2 + m_e^2 y)}{s (s -4 m_e^2)},\displaybreak[0]\nonumber\\
k_T^2 =& K^2 - \frac{m_e^2 K^4 + (s - 2 m_e^2)^2 z (K^2 + m_e^2 z)}{s (s -4 m_e^2)},\displaybreak[0]\nonumber\\
C     =& -(Q^2 + K^2 + m_H^2) + \frac{s - 2 m_e^2}{s (s -4 m_e^2)} \left[ Q^2 K^2\right.\displaybreak[0]\nonumber\\
       &\left.+ 2 m_e^2 (y K^2 + z Q^2) + (s - 2 m_e^2)^2 y z \right].\displaybreak[0]
\end{align}

Substituting Eq.~\eqref{dPS3} into Eq.~\eqref{dsigmatotaldPS3}, we finally obtain
\begin{widetext}
\begin{align}\label{dsigmatotaldPS3cal}
&\frac{\mathrm d\sigma_{AB}^{\gamma^\ast\gamma^\ast\to H}}{\mathrm dQ^2 \mathrm dK^2 \mathrm dy \mathrm dz}
= \frac{(p_A \cdot p_B)^2}{32 (2 \pi)^4 I_{AB}^3} \left[\frac{e^2}{Q^2} \frac{e^2}{K^2} \rho_A^{\mu\nu}(q)\rho_B^{\rho\sigma}(k)\mathcal{M}_{\mu\rho; \nu\sigma}(q, k)\right] \Theta(q_T^2) \Theta(k_T^2) \Theta(p_{H}^0) \frac{\Theta(\Delta_\varphi)}{\sqrt{\Delta_\varphi}},\displaybreak[0]
\end{align}
where the contraction of the two leptonic density matrices with the hard-scattering tensor can be written explicitly in terms of $F_1$ and $F_2$ as
\begin{align}\label{rhoABMAB}
  \rho_A^{\mu\nu}(q)\rho_B^{\rho\sigma}(k)
    \mathcal M_{\mu\rho; \nu\sigma}(q,k)
= & \left(\frac{e^2 g}{16 \pi^2 q \cdot k}\right)^2 \Bigg\{|F_1|^2\Bigg[Q^2 K^2 + \big[2 y (p_A \cdot p_B) - q \cdot k\big]^2+\big[2 z (p_A \cdot p_B)-q \cdot k\big]^2\nonumber\displaybreak[0]\\
  & \left. + \frac{16 (p_A \cdot p_B)^2}{Q^2 K^2}\big[q \cdot k - y z (p_A \cdot p_B)\big]^2 - 4 m_e^2 (q \cdot k)^2 \left(\frac{1}{Q^2} + \frac{1}{K^2}\right)\right]\nonumber\displaybreak[0]\\
  &+ \frac{2\operatorname{Re}\!\left(F_1^\ast F_2\right)}{(q \cdot k)^2 - Q^2 K^2}\Bigg[Q^2 K^2 \big[(q \cdot k)^2 - Q^2 K^2 - 4(p_A \cdot p_B)^2(y - z)^2\big]\nonumber\displaybreak[0]\\
  &+ 2\big[2y(p_A\cdot p_B) - q \cdot k\big]\big[2z(p_A\cdot p_B)-q \cdot k\big]\Big[2 (p_A \cdot p_B)\big(q \cdot k - y z (p_A \cdot p_B)\big) - Q^2 K^2\Big] \Bigg]\nonumber\displaybreak[0]\\
  &+ \frac{Q^2 K^2|F_2|^2}{\big[(q \cdot k)^2 - Q^2 K^2\big]^2}\Big[Q^2 K^2 - 4 y (p_A \cdot p_B)\big(q \cdot k - y (p_A \cdot p_B)\big)\Big]\nonumber\displaybreak[0]\\
  &\times  \Big[Q^2 K^2 - 4 z (p_A \cdot p_B)\big(q \cdot k - z (p_A \cdot p_B)\big)\Big]\Bigg\}.\displaybreak[0]
\end{align}
\end{widetext}
This decomposition allows us to assess the relative contributions of the $|F_1|^2$, $|F_2|^2$ and interference terms to the cross section.

\section{Transition form factors}
\label{transition ffs}

Two-photon fusion and its inverse probe the $H \gamma \gamma$ vertex at $Q^2 = K^2 = 0$.
The SM amplitude first arises at one loop.
In extensions of the SM, new charged particles that couple to the Higgs boson can also contribute to the amplitude~\cite{Djouadi:1996pb, Tran:2023xzn}.
As a result, the calculations for one-loop and higher-loop contributions to the amplitudes play a fundamental role in constraining new physics parameters.
In $e^- \gamma$ collisions, the single-virtual subprocess $\gamma^\ast \gamma \to H$ probes a single TFF that depends on $Q^2$~\cite{Watanabe:2013ria, Watanabe:2014xaa}.
In $e^- e^+ \to e^- e^+ H$, the amplitude for the fusion of two spacelike photons involves two independent TFFs, each of which depends on both $Q^2$ and $K^2$.
Experimentally, a two-photon event is single-tagged if only one scattered lepton is detected and double-tagged if both are detected.
The measured energy and scattering angle of each tagged lepton determine the virtuality of the photon it emitted~\cite{Boyko:2021dml}.
Tagging can thus probe the relative contributions of the two TFFs through the double-differential cross section $d^2\sigma/(dQ^2\,dK^2)$.
In this section, we define the dimensionless Higgs TFFs $G_1(Q^2,K^2)$ and $G_2(Q^2,K^2)$ by rescaling the coefficients $F_1(Q^2, K^2)$ and $F_2(Q^2, K^2)$ in Eq.~\eqref{ampli_rr}.

\subsection{Form factors for doubly virtual photon fusion}
\label{double_virtual photon FFs}

\begin{figure}[htbp]
  \centering
  \includegraphics[width=0.45\textwidth]{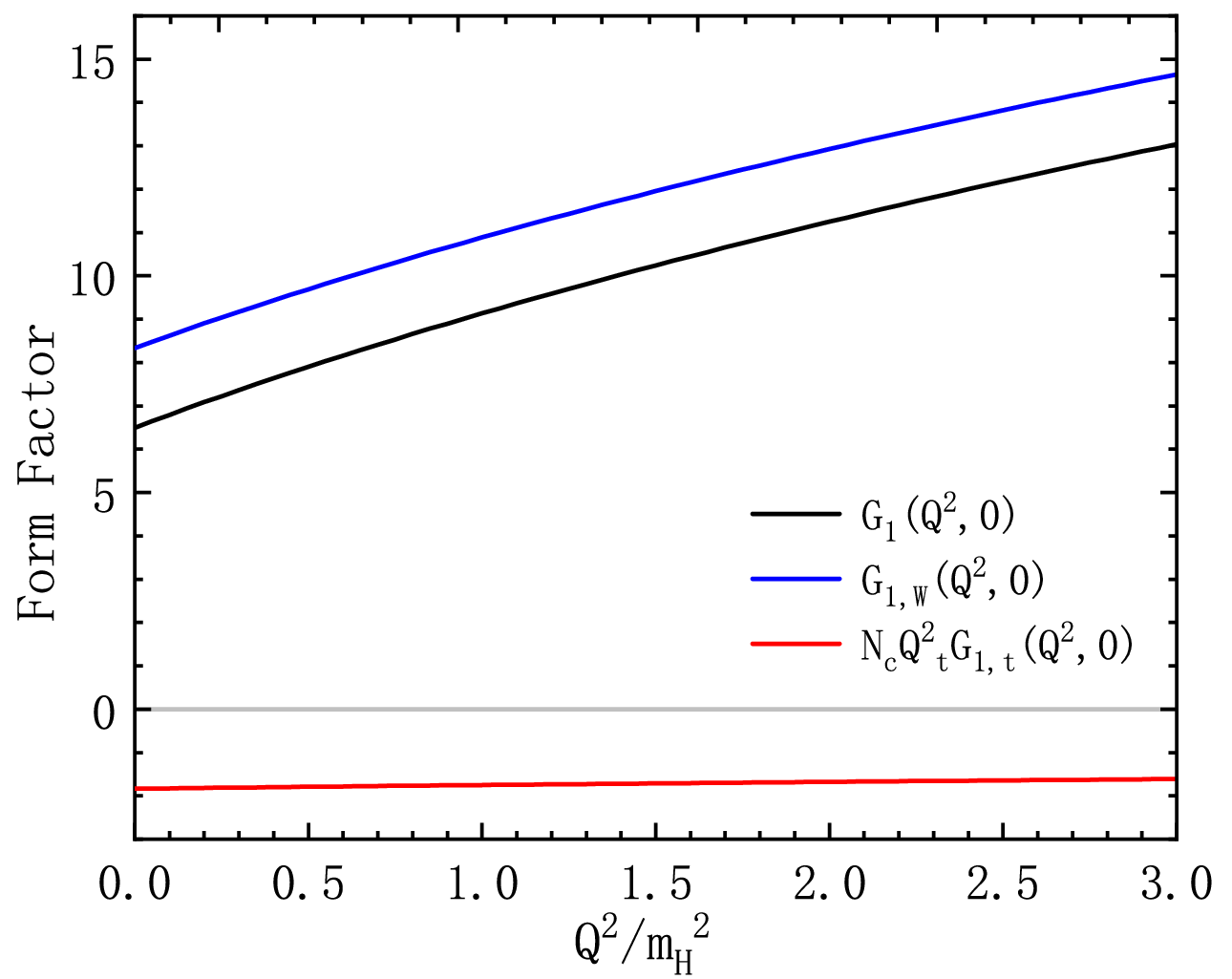}
  \caption{The $Q^2/m_H^2$ distribution of transition form factors.
  Red, blue and black curves correspond to top-quark, $W$-boson and total contributions, respectively.}
\label{fig:Form_facotr_comp}
\end{figure}

For $\gamma^\ast \gamma^\ast\to H$, the dimensionless TFFs $G_i$ are related to the coefficients $F_i$ by
\begin{align}\label{appF-dimensionless-definition}
\!\!\!\!G_i(Q^2,K^2) = \frac{-2 m_W}{m_H^2 + Q^2 + K^2} F_i(Q^2,K^2),\quad i = 1, 2.\!\!\!\!\displaybreak[0]
\end{align}
Using Eqs.~\eqref{F1} and~\eqref{F2}, we obtain
\begin{align}\label{appF-loop-split}
G_i(Q^2, K^2) = N_c Q_t^2 G_{i, t}(Q^2, K^2) + G_{i, W}(Q^2, K^2),\displaybreak[0]
\end{align}
where the top-quark and $W$-boson loop functions are given by 
\begin{align}
 \label{appF-top-normalization}
G_{i, t}(Q^2, K^2) &= - \frac{4 m_t^2}{m_H^2 + Q^2 + K^2}S_i^{(t)}(Q^2, K^2),\displaybreak[0]\\
 \label{appF-W-normalization}
G_{i, W}(Q^2, K^2) &= \frac{2 m_W^2}{m_H^2 + Q^2 + K^2} S_i^{(W)}(Q^2, K^2).\displaybreak[0]
\end{align}
The functions $S_i^{(t)}(Q^2, K^2)$ and $S_i^{(W)}(Q^2, K^2)$ are given explicitly in Eqs.~\eqref{S1t}--\eqref{S2W}.
Similar combinations for the time-like virtuality, which are different from our space-like case, appear in the Higgs decay processes $H \rightarrow \gamma^\ast \gamma^\ast$, $H \rightarrow \gamma^\ast \gamma$, $H \rightarrow \gamma \gamma$, $H \rightarrow Z^\ast \gamma$, and $H \rightarrow Z \gamma$~\cite{Romao:1998sr, Gunion:1990Bo, Phan:2021ywd}.
When the photon emitted from $B$ is on shell ($K^2 = 0$), $T_2^{\nu\rho}\epsilon_\rho(k) |_{K^2=0} = 0$ by the transversality.
Thus, $G_2(Q^2,0)$ does not contribute to the physical amplitude even if the form factor itself is nonzero.
In this singly virtual limit, the loop functions entering $G_{1}(Q^2,0)$ are given by
\begin{align}
 \label{appF-top-K20}
G_{1, t}(Q^2,0) &= -\frac{\tau_t}{1 + \rho_{q t} \tau_t} S_1^{(t)}(Q^2, 0),\displaybreak[0]\\
\label{appF-W-K20}
G_{1, W}(Q^2,0) &= \frac{\tau_W}{2 (1 + \rho_{q W} \tau_W)} S_1^{(W)}(Q^2, 0),\displaybreak[0]
\end{align}
where $\rho_{q t}, \tau_t, \rho_{q W}$ and $\tau_W$ are defined in Appendix~\ref{PV-Integral}.
They satisfy the relation: $G_1(Q^2,0) = N_c Q_t^2 G_{1, t}(Q^2, 0) + G_{1, W}(Q^2, 0)$, which coincide with the results for the top-quark and $W$-boson loop contributions to the virtual and real two-photon process in Ref.~\cite{Watanabe:2013ria}.
Our expressions for $S_1^{(t)}(Q^2, 0)$ and $S_1^{(W)}(Q^2, 0)$ are exactly the same as those given in Ref.~\cite{Watanabe:2014xaa}.
Fig.~\ref{fig:Form_facotr_comp} shows $N_c Q_t^2 G_{1, t}(Q^2, 0)$, $G_{1, W}(Q^2, 0)$, and their sum $G_1(Q^2,0) $ [Eq.~\eqref{appF-loop-split}] as functions of $Q^2/m_H^2$.
Over the range shown, the $W$-boson contribution $G_{1, W}(Q^2,0)$ is much larger in magnitude than that of top-quark $N_c Q_t^2 G_{1, t}(Q^2, 0)$ and grows with $Q^2$.
$G_{1, t}(Q^2, 0)$ is negative and depends only weakly on $Q^2$.
The total TFF $G_1(Q^2, 0)$ therefore rises with $Q^2$ and remains below the $W$-boson curve, in agreement with the results of Refs.~\cite{Watanabe:2013ria, Watanabe:2014xaa}.

With $ K^2 = 0$, taking $Q^2 \to 0$ puts both photons on shell, and Eqs.~\eqref{appF-top-K20} and ~\eqref{appF-W-K20} reduce to
\begin{align}
 \label{appF-top-D0}
G_{1, t}(0,0) &= - \tau_t S_1^{(t)}(0, 0),\displaybreak[0]\\
\label{appF-W-D0}
G_{1, W}(0,0) &= \frac{\tau_W}{2} S_1^{(W)}(0, 0),\displaybreak[0]
\end{align}
where
\begin{align}\label{STt-DEPA-analytic}
\!\!\!\!\!S_1^{(t)}(0,0)
& = 2 \left[1 + \left(1 - \tau_t\right) \arcsin^2 \left(\tau_t^{-1/2}\right)\right],\!\!\displaybreak[0]\\
\label{STW-DEPA-analytic}
\!\!\!\!\!S_1^{(W)}(0,0)
&= 6 + 4 \tau_W^{- 1} + 6 \left(2 - \tau_W\right) \arcsin^2 \left(\tau_W^{-1/2}\right).\!\!\displaybreak[0]
\end{align}
The resulting form factors $G_{1, t}(0, 0)$ and $G_{1, W}(0, 0)$ reproduce the standard top-quark and $W$-boson loop functions entering the $H \to \gamma \gamma$ decay amplitude~\cite{Ellis:1975ap, Shifman:2011ri, Ioffe:1976sd, Rizzo:1979mf, Gavela:1981ri, Marciano:2011gm, Gunion:1990Bo}.
For two on-shell photons, summing the squared decay amplitude over the photon polarizations gives $\sum_{\mathrm{pol}} |\mathcal M(H \to \gamma \gamma)|^2 = \frac{1}{2}\left(\frac{e^2 g m_H^2}{16 \pi^2 m_W}\right)^2 |G_1(0, 0)|^2 $.
Integrating over the two-body phase space yields the partial decay width~\cite{Marciano:2011gm}
\begin{align}\label{appF-width-matching}
 \Gamma(H\to\gamma\gamma)
&= \frac{G_F \alpha_{\mathrm{em}}^2 m_H^3}{128 \sqrt{2} \pi^3} |G_1(0, 0)|^2,
\end{align}
where $\alpha_{\mathrm{em}} = e^2 / 4\pi$ and $G_F = g^2 / (4 \sqrt{2} m_W^2)$ are the fine-structure constant and Fermi constant, respectively~\cite{Ma:2015ykd}.
This expression is equivalent to the standard one-loop formula in Eqs. (2.45)-(2.47) of Ref.~\cite{Djouadi:2005gi}.
Using our input parameters, we obtain $\Gamma(H \to \gamma \gamma)=9.1436\times10^{-6}~\mathrm{GeV}$, in agreement with the leading-order result reported by Davies and Herren~\cite{Davies:2021zbx}.

\subsection{Higgs production via $Z^\ast \gamma^\ast$ fusion}
\label{Virtual Zr fusion}

At $e^+e^-$ colliders, Higgs-strahlung $e^- e^+ \to Z H$, $Z Z$ fusion and $W W$ fusion can contribute to the background~\cite{Watanabe:2013ria}.
Previous studies have shown that these backgrounds can be substantially suppressed through a suitable choice of collision energy and event-selection~\cite{Boyko:2021dml}.
For example, at $\sqrt{s} = 240~\mathrm{GeV}$, requiring a single tagged lepton with $30~\mathrm{mrad}< \theta_{\rm tag} < 24^\circ$ and $E_{\rm tag}> 15~\mathrm{GeV}$ significantly suppresses the competitive processes. 
Loop-induced $Z^*\gamma^*$ fusion also produces the $e^-e^+H$ final state and thus competes with $\gamma^\ast \gamma^\ast$ fusion.
Watanabe et al.~\cite{Watanabe:2014xaa} studied the corresponding $Z^\ast \gamma$ fusion contribution to $e \gamma \to eH$, where the incident photon is on shell.
Here we extend this comparison to the doubly virtual case by evaluating the contribution of $Z^\ast(q) \gamma^\ast(k)$ and $\gamma^\ast(q) \gamma^\ast(k)$ fusion to the $e^- e^+ \to e^- e^+ H$ cross section under identical kinematical conditions.
We thus quantify the relative contribution of $Z^\ast \gamma^\ast$ fusion across the $(Q^2, K^2)$ plane and identify the regions where this channel may affect the extraction of the TFFs for $\gamma^\ast \gamma^\ast \to H$.

We evaluate the one-loop diagrams for $Z^\ast \gamma^\ast \to H$, retaining only the top-quark and W-boson contributions.
The loop topologies are analogous to those shown for $\gamma^\ast \gamma^\ast$ fusion in Figs.~\ref{fig:feyn_top} and~\ref{fig:feyn_W}.
In the scattering amplitude, we replace the photon propagator carrying momentum $q$ from lepton to the loop with that of a $Z$ boson of mass $m_Z$ and use the corresponding $Z$ couplings.
The resulting one-loop vertex is given by
\begin{align}\label{zg8-hard-vertex}
\mathcal A_{Z \gamma}^{\mu\nu}(q, k)
= & \frac{e g^2 \cos\theta_W}{4 \pi^2} \left[F_{1}^{Z \gamma} (m^2, Q^2, K^2) \mathcal T_1^{\mu\nu}\right.\displaybreak[0]\nonumber\\
  &\left.+ F_{2}^{Z \gamma} (m^2, Q^2, K^2) \mathcal T_2^{\mu\nu}\right],\displaybreak[0]
\end{align}
where $\mathcal T_1^{\mu \nu}$ and $ \mathcal T_2^{\mu \nu}$ are the tensor structures defined in Eq.~\eqref{tensor1}.
We define $J_{Z \mu} = \bar{u}(A') \gamma_\mu (f_{Ze} + \gamma_5) u(A)$, the scattering amplitude for $Z^\ast \gamma^\ast$ fusion is then
\begin{align}
\mathcal M_{Z \gamma}
&=\left(\frac{e^2 g^3}{16 \pi^2}\right)\frac{J_{Z \mu}J_{\gamma \nu}}{(Q^2 + m_Z^2) K^2}\left[F_{1}^{Z \gamma}\mathcal T_1^{\mu \nu}+F_{2}^{Z \gamma}\mathcal T_2^{\mu \nu}\right],\displaybreak[0]
\end{align}
with
\begin{align}\label{F-mixed}
 F_{i}^{Z\gamma}
 =& -\frac{m_t^2}{8 m_W \cos^2 \theta_W} N_c Q_t f_{Zt} S_{Z \gamma, i}^{(t)}(m_{t}^2, m_{H}^2, Q^2,K^2)\displaybreak[0]\nonumber\\
  &+ \frac{m_W}{4} S_{Z \gamma, i}^{(W)}(m_{W}^2, m_{H}^2, Q^2,K^2),\quad i = 1, 2.\displaybreak[0]
\end{align}
The vector part of the $Z$-boson coupling to the electron and the top-quark are
\begin{align}\label{Z_vec_coups}
 f_{Ze} = - 1 + 4 \sin^2 \theta_W,
 \qquad
 f_{Zt} = 1 - \frac83 \sin^2 \theta_W,\displaybreak[0]
\end{align}
where $\theta_{W}$ is the Weinberg angle.
The axial-vector contributions from the $Z t \bar t$ vertex cancel when the top-quark loops are summed.
The loop functions satisfy
\begin{align}\label{S-Zr}
S_{Z \gamma, i}^{(t)}
&= S_i^{(t)}(m_{t}^2,m_{H}^2,Q^2,K^2),\displaybreak[0]\nonumber\\
\displaybreak[0]\nonumber\\
S_{Z \gamma, i}^{(W)}
&= S_i^{(W)}(m_{W}^2,m_{H}^2,Q^2,K^2),\qquad i = 1, 2,\displaybreak[0]
\end{align}
where $S_i^{(t)}$ and $S_i^{(W)}$ have been given in Sec.~\ref{Gen_form}.

With a $Z$-boson in place of the photon in Fig.~\ref{fig:epprog}, the differential cross section for Higgs production is
\begin{align}
\!\!\!\!\mathrm d\sigma_{AB}^{Z^\ast\gamma^\ast\to H}
=& \frac{1}{4 I_{AB}}\Bigg[\frac{g^2}{16 \cos^2 \theta_W}\frac{Q^2}{(Q^2 + m_Z^2)^2}\frac{e^2}{K^2}\displaybreak[0]\nonumber\\
 & \times \rho_{A ,Z}^{\mu \nu}(q) \rho_B^{\rho\sigma}(k) \mathcal M^{Z \gamma}_{\mu \rho; \nu \sigma}(q, k) \Bigg]\mathrm d\mathrm{PS}_3,\displaybreak[0]
\end{align}
where $\rho_B^{\rho\sigma}$, defined in Eq.~\eqref{rhoAB}, is the density matrix for virtual-photon emitted from B side.
The symmetric part of the leptonic density matrix for $Z^\ast$ boson from A side is
\begin{align}\label{rhoZr}
 \rho_{A,Z}^{\mu\nu} = (1 + f_{Ze}^2)\rho_A^{\mu\nu} - \frac{4m_e^2}{Q^2}g^{\mu\nu}.\displaybreak[0]
\end{align}
The antisymmetric term arising from vector-axial vector interference does not contribute to the $Z^\ast \gamma^\ast$ cross section.
In terms of the two-photon tensor in Eq.~\eqref{amp_squared}, the hard scattering tensor for $Z^\ast \gamma^\ast$ fusion is
\begin{align}
\!\!\!\!\mathcal M^{Z\gamma}_{\mu \rho; \nu \sigma} = \frac{16 g^2 \cos^2\theta_W}{e^2} \left.\mathcal M_{\mu \rho; \nu \sigma}\right|_{F_1 \to F_1^{Z \gamma},\; F_2 \to F_2^{Z \gamma}}.\displaybreak[0]
\end{align}
Using the density matrix in Eq.~\eqref{rhoZr}, we obtain
\begin{align}\label{zg8-contraction-reuse}
\rho_{A, Z}^{\mu \nu} \rho_B^{\rho \sigma} \mathcal M^{Z \gamma}_{\mu \rho; \nu \sigma}
 =& \Big[(1 + f_{Ze}^2) \left(\rho_A^{\mu \nu} \rho_B^{\rho \sigma} \mathcal M^{Z \gamma}_{\mu \rho; \nu \sigma}\right)\displaybreak[0]\nonumber\\
  & - \frac{4 m_e^2}{Q^2} \left(g^{\mu \nu} \rho_B^{\rho \sigma} \mathcal M^{Z \gamma}_{\mu \rho; \nu \sigma}\right)\Big],\displaybreak[0]
\end{align}
where the contraction in the first term is obtained from rhs of Eq.~\eqref{rhoABMAB} by replacing $F_i$ with $F_i^{Z \gamma}$ for $i = 1, 2$.
The contraction in the second term is
\begin{widetext}
\begin{align}
g^{\mu \nu} \rho_B^{\rho \sigma} \mathcal M^{Z \gamma}_{\mu \rho; \nu \sigma}
=& \frac{e^2 g^4 \cos^2\theta_W}{16 \pi^4} \Bigg\{\left(- 2 + \frac{4 m_e^2}{K^2}\right)\left|F_1^{Z \gamma}\right|^2 - \left(\frac{\bigl[q \cdot (2 p_B - k)\bigr]^2}{(q \cdot k)^2 - Q^2 K^2} - 1\right)\left(\left|F_1^{Z \gamma}\right|^2 - \frac{Q^2 K^2}{(q \cdot k)^2}\left|F_1^{Z \gamma} + F_2^{Z \gamma}\right|^2\right)\Bigg\}.\displaybreak[0]
\end{align}
\end{widetext}
These expressions give the contribution of $Z^\ast \gamma^\ast$ fusion to $e^- e^+ \to e^- e^+ H$ when the electron emits the virtual $Z$-boson.
In Sec.~\ref{Numerical results}, we compare the differential and total cross sections for this channel with those for $\gamma^\ast \gamma^\ast$ fusion over the same three-body phase space.

\section{Numerical results}
\label{Numerical results}

\begin{figure*}[htbp]
  \centering
  \includegraphics[width=0.45\textwidth]{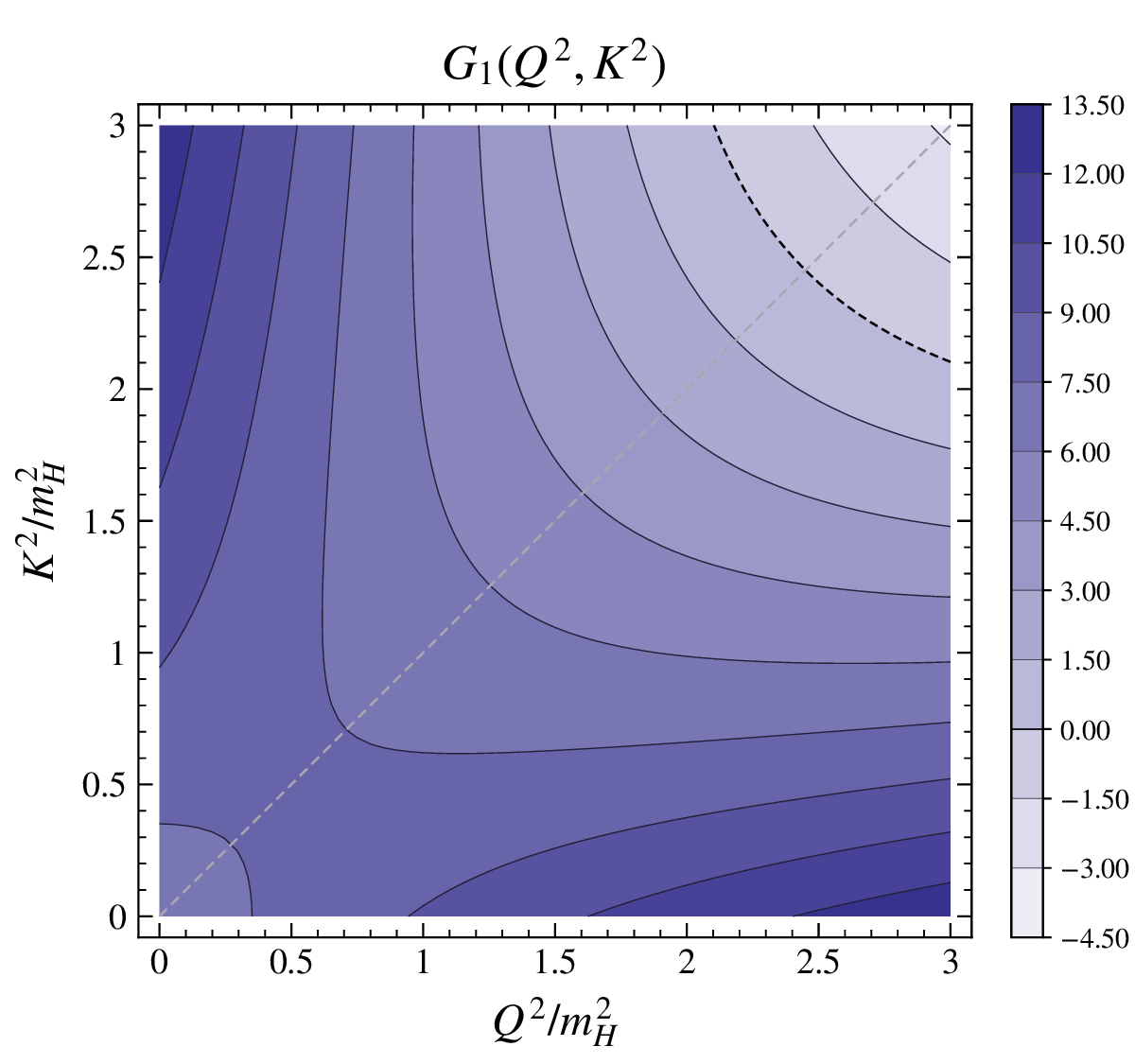}
  \includegraphics[width=0.45\textwidth]{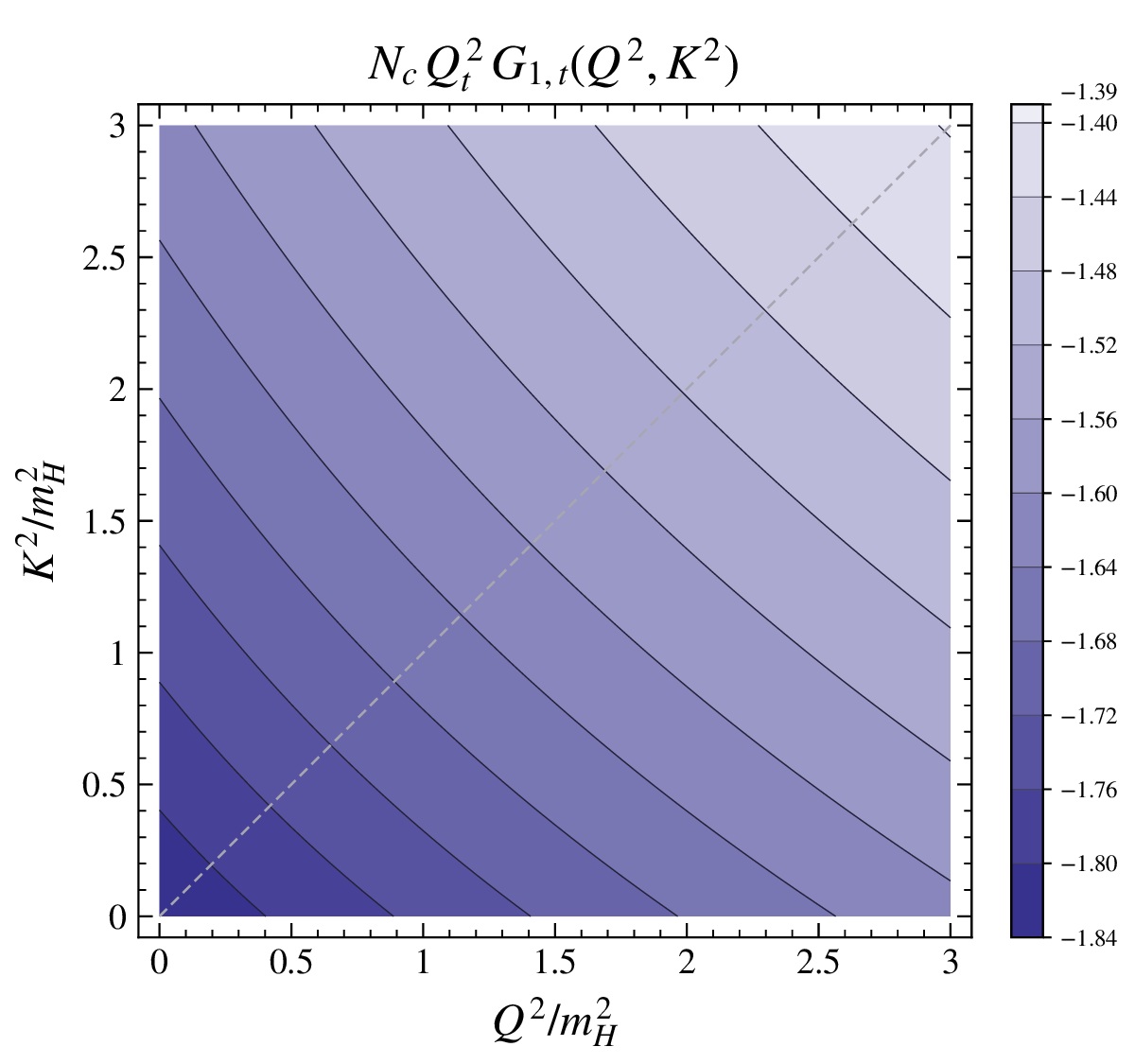}\\
  \includegraphics[width=0.45\textwidth]{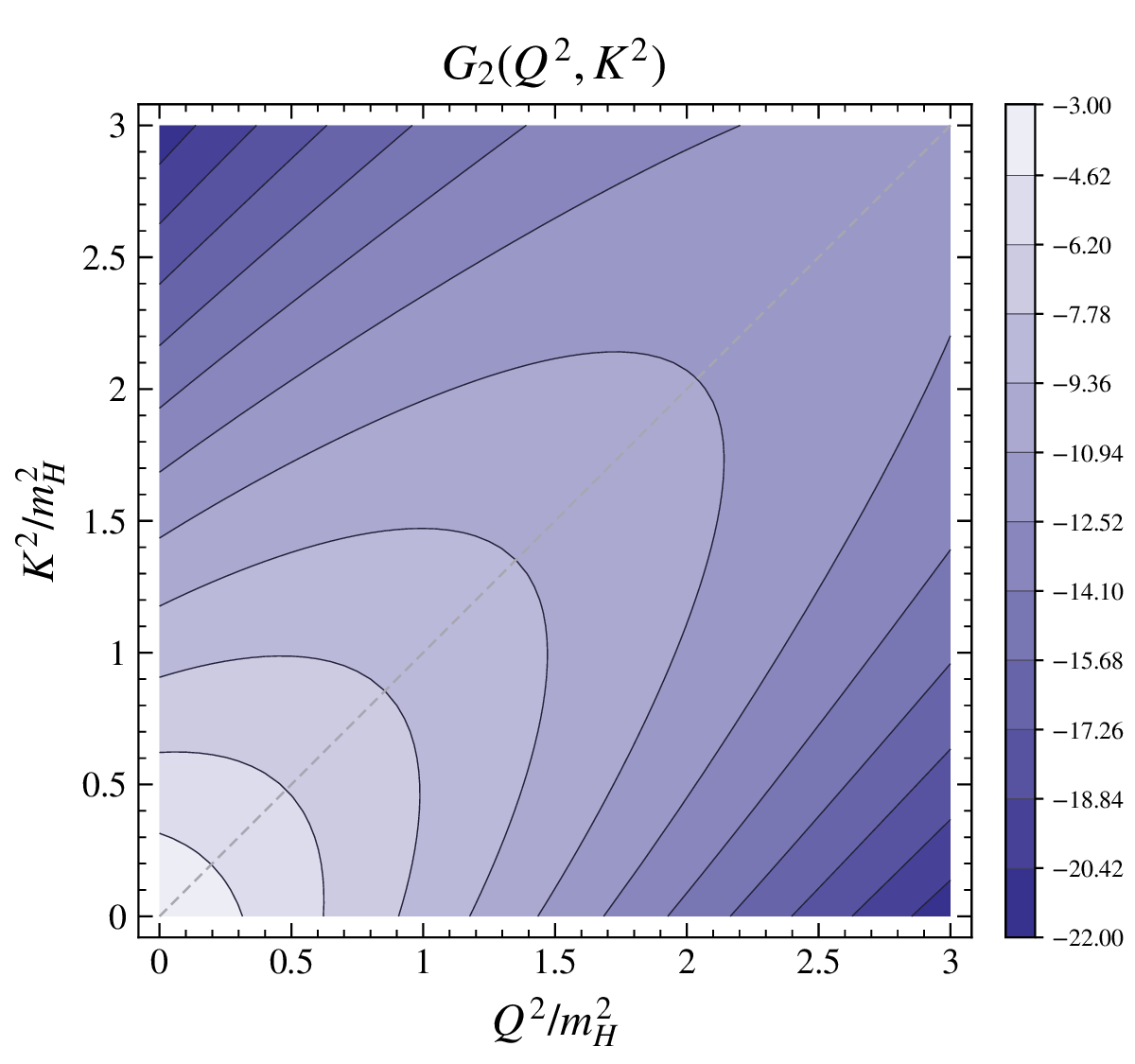}
  \includegraphics[width=0.45\textwidth]{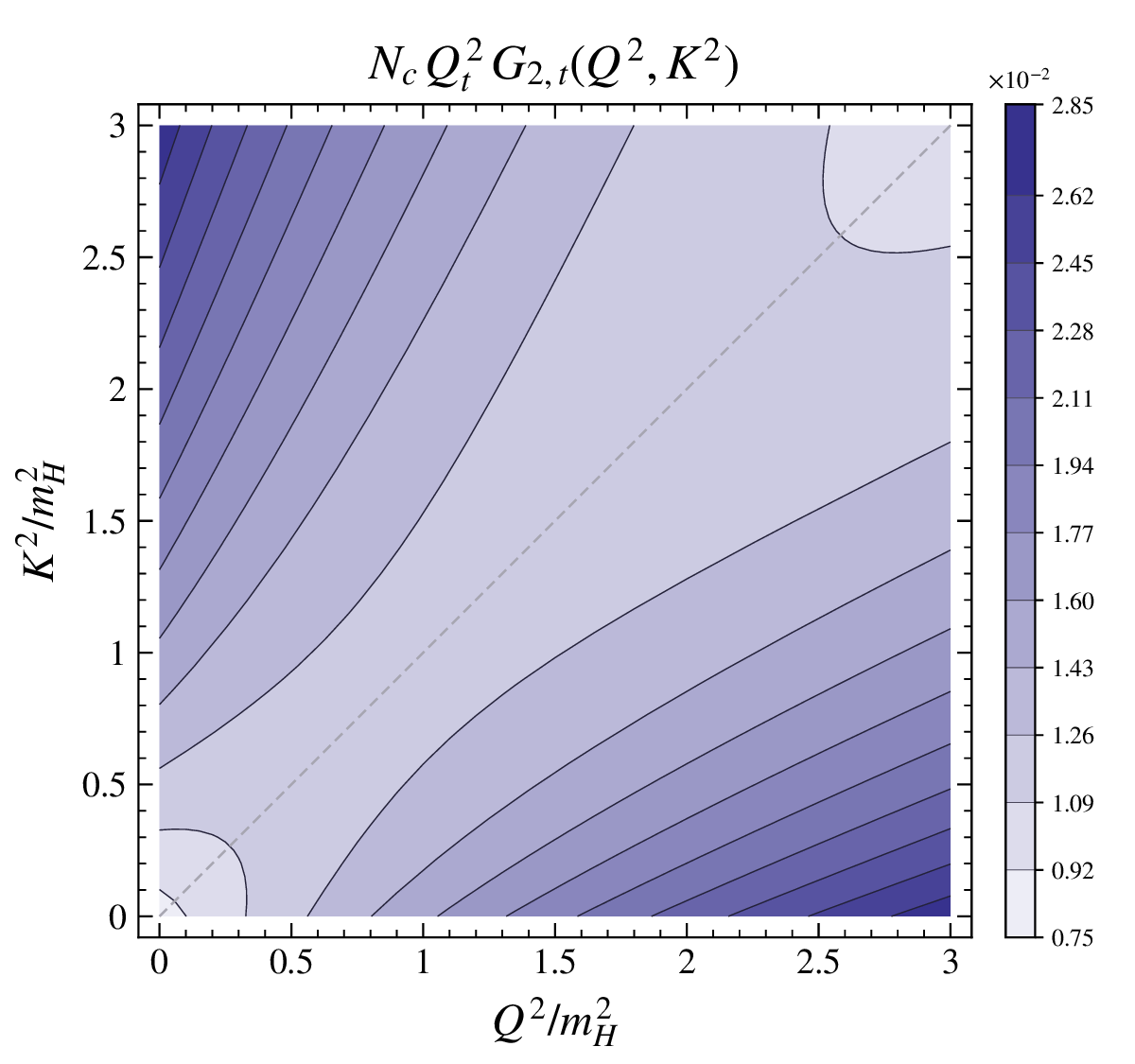}
  \caption{Transition form factors as functions of $Q^2/m_H^2$ and $K^2/m_H^2$.
  The upper and lower panels show the transition form factors $G_1(Q^2, K^2)$ and $G_2(Q^2, K^2)$, respectively.
  The left panels plot the distribution of total contributions $G_i(Q^2, K^2)$ which is the sum of top-quark and $W$-boson loop contributions, while the right panels plot the distribution of top-quark contributions $N_c Q_t^2 G_{i, t}(Q^2, K^2)$.
  Black dashed curve in the upper-left panel marks $G_1(Q^2, K^2) = 0$.
  Gray dashed lines mark the symmetry axis $Q^2/m_H^2 = K^2/m_H^2$.}
\label{fig:TRans_FF_double}
\end{figure*}

\begin{figure*}[htbp]
  \centering
  \includegraphics[width=0.45\textwidth]{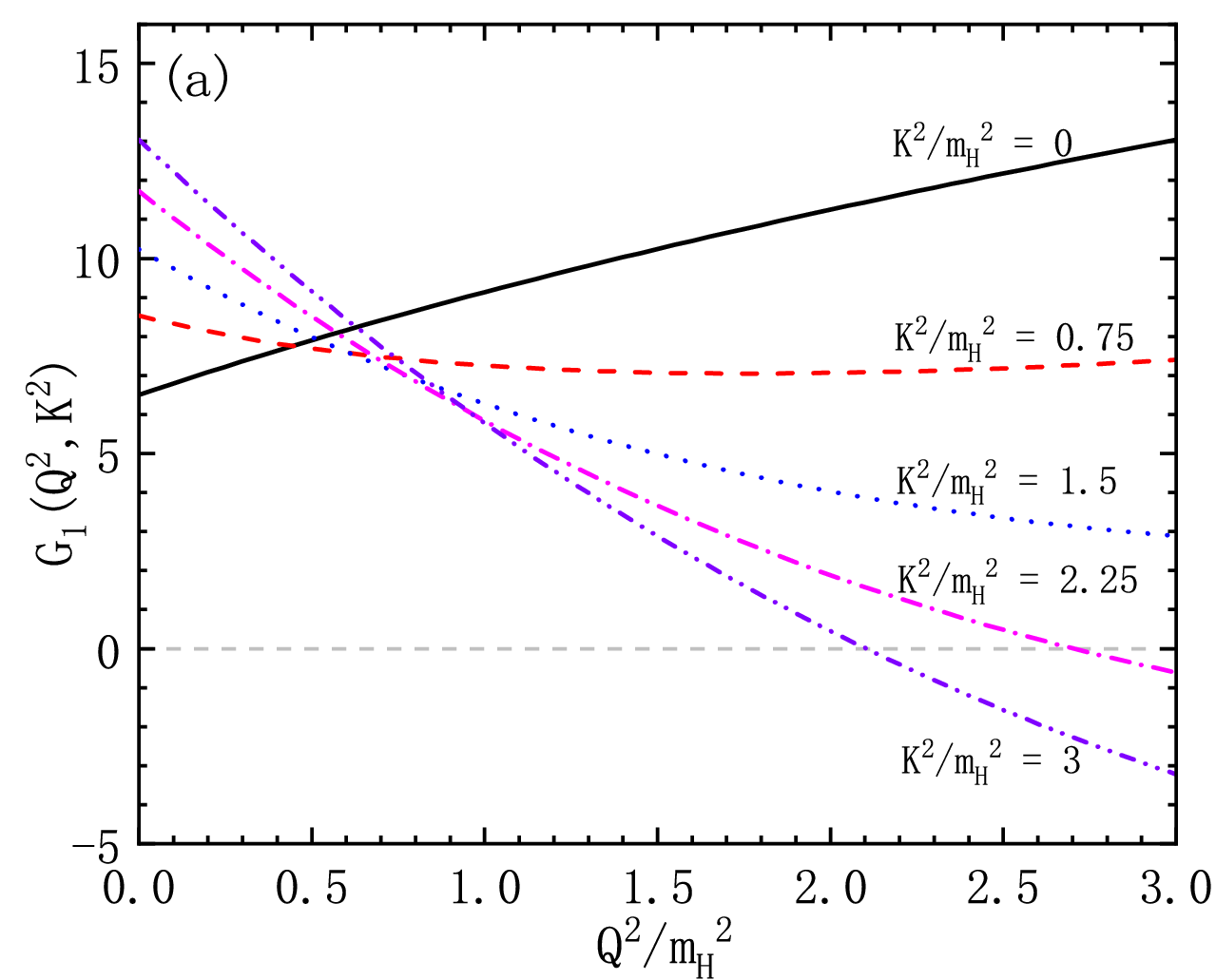}
  \includegraphics[width=0.46\textwidth]{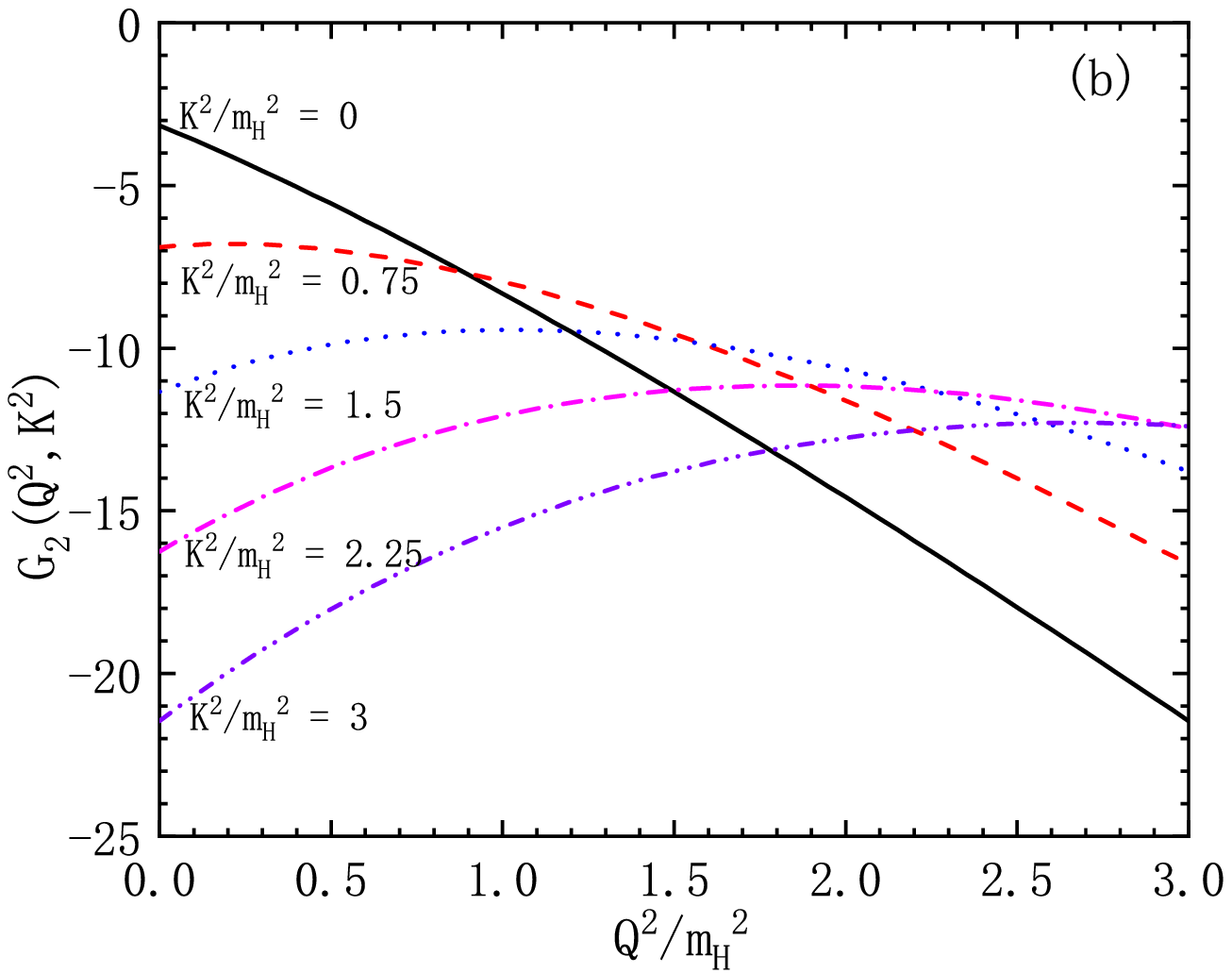}
  \caption{Transition form factors $G_1$ (panel (a)) and $G_2$ (panel (b)) as functions of $Q^2/m_H^2$ for different fixed values of $K^2/m_H^2$.
  The gray dashed line indicates $G_1(Q^2, K^2) = 0$.}
  \label{fig:Trans_FF_fixed}
\end{figure*}

In this section, we present numerical results for Higgs boson production via $\gamma^\ast \gamma^\ast$ fusion in $e^-e^+$ collisions.
The mass inputs from the PDG~\cite{ParticleDataGroup:2026mpi} are 
\begin{align}\label{mass}
m_H &= 125.13~\mathrm{GeV},     & m_t &= 172.60~\mathrm{GeV},\displaybreak[0]\nonumber\\
m_Z &= 91.19~\mathrm{GeV},      & m_W &= 80.36~\mathrm{GeV},\displaybreak[0]
\end{align}
and the coupling constants are given by
\begin{align}
e^2 =4\pi\alpha_{\mathrm{em}}, \qquad \cos\theta_W  &= \frac{m_W}{m_Z}, \qquad g= \frac{e}{\sin\theta_W}.\displaybreak[0]
\end{align}

\subsection{Transition form factors}
\label{Trans FF Numer}

Fig.~\ref{fig:TRans_FF_double} shows the TFFs $G_1(Q^2, K^2)$ (upper panels) and $G_2(Q^2, K^2)$ (lower panels) as functions of the scaled photon virtualities $Q^2/m_H^2$ and $K^2/m_H^2$.
The left panels plot the total form factor, which is the sum of top-quark and W-boson loop contributions, while the right panels plot the top-quark contribution $N_c Q_t^2 G_{i, t}(Q^2, K^2)$.
All panels are symmetric under the interchange $Q^2 \leftrightarrow K^2$, as required by photon exchange symmetry.
Over most of the plotted region, the top-quark contribution is much smaller in magnitude than the total form factor, indicating that the W-boson loop dominates both form factors.

In the upper panels, we find $G_1$ reaches its largest values near the single virtual ends.
$G_{1,t}$ remains negative and varies only weakly over the plotted range.
Along the single-virtual boundary $K^2 = 0$, the positive $W$-boson contribution drives the increase of $G_1$ with $Q^2$.
As $Q^2 \to \infty$, $G_1(Q^2, 0) \sim 2 \log^2 \frac{Q^2}{m_W^2}$, while $G_{1,t}(Q^2, 0)$ tends to zero as $-\frac{2 m_t^2}{Q^2}\log^2 \frac{Q^2}{m_t^2}$, in agreement with Ref.~\cite{Watanabe:2013ria}.
Unlike the existing single-virtual case, the doubly virtual case exhibits new features induced by the second photon virtuality. 
$G_1$ depends strongly on how the total virtuality is shared between them. 
At fixed $Q^2 + K^2 = 3 m_H^2$, $G_1$ decreases from $13.5$ at the single-virtual endpoint to $5$ at $Q^2 = K^2 = 1.5 m_H^2$, a reduction of about $62 \%$. 
Along the diagonal $Q^2 = K^2$, $G_1$ peaks at $7.68$ for $(0.5, 0.5)$ and crosses zero near $(2.5, 2.5)$. 
At the zero crossing, the positive $W$-boson contribution cancels the negative top-quark contribution. 
And the $W$-boson contribution itself turns negative farther along the diagonal. 
This differs from the single-virtual case, where the $W$-boson contribution remains positive and dominates $G_1$ throughout the $Q^2$ range studied by Watanabe et al.~\cite{Watanabe:2013ria}. 
Thus, a nonzero $K^2$ changes the relative magnitudes of the $W$-boson and top-quark contributions, allowing them to nearly cancel and strongly suppress $G_1$ in parts of the doubly virtual region.

In the lower panels, $G_2$ is negative throughout the plotted region, while the top-quark contribution $N_c Q_t^2 G_{2,t}$ is positive and small in magnitude. 
Both reach their largest magnitudes at the single-virtual endpoints. 
Along the diagonal $Q^2 = K^2$, $G_2$ decreases monotonically from $-3$ to $-12$, with a more gradual decrease at larger virtualities. 
At fixed $Q^2 + K^2 = 3 m_H^2$, $|G_2|$ reduces from $22$ at $(3,0)$ to about $10$ at $(1.5, 1.5)$. 
Although $G_2$ itself is finite and nonzero, its contribution to the single-virtual amplitude vanishes because $\mathcal T_2^{\mu\nu}\epsilon_\nu=0$ for a physical polarization of the real photon. 
With both photons virtual, the fusion amplitude is proportional to $G_2$ along the $G_1 = 0$ contour (see upper-left panel). 
Regions where $G_1$ is suppressed can therefore provide sensitivity to $G_2$ through the differential cross section. 
We examine the relative size of the $|G_2|^2$ contribution in Fig.~\ref{fig:G2_vs_total}. 

To directly illustrate how the second photon virtuality affects the $Q^2$ dependence of the TFFs, we plot $G_1$ (left panel) and $G_2$ (right panel) as functions of $Q^2/m_H^2$ for several fixed $K^2/m_H^2$ in Fig.~\ref{fig:Trans_FF_fixed}. 
The black solid curve in each panel shows the single-virtual result ($K^2 = 0$) for reference. 
We observe that the new features emerge in the $Q^2$ dependence with varying $K^2$.
In panel (a), $G_1$ changes from a monotonic rise at $K^2=0$ to an increasingly steep decline at larger $K^2$.
At $K^2/m_H^2 = 2.25$ and $3$, $G_1$ changes sign as $Q^2$ increases, with the zero crossing occurring at a smaller $Q^2$ for the larger $K^2$. 
This shift further quantifies the impact of $K^2$ on $G_1 = 0$ in Fig.~\ref{fig:TRans_FF_double}. 
In panel (b), $G_2$ decreases monotonically with $Q^2$ at $K^2 = 0$.
For each nonzero $K^2$ shown, $G_2$ first rises to a maximum and then decreases. 
The maximum shifts to larger $Q^2$ as $K^2$ increases.
Therefore, the second virtuality $K^2$ substantially alters the $Q^2$ dependence of TFFs. 
This motivates our assessment of finite-$K^2$ effects on the inclusive spectrum $d\sigma/dQ^2$ in Fig.~\ref{fig:CS_InteK2_vs K20}. 
Accounting for these effects may help improve TFF extraction from single tagging measurements.

\subsection{Differential cross sections}
\label{Dcross Se Numer}

\begin{figure}[htbp]
  \centering
  \includegraphics[width=0.45\textwidth]{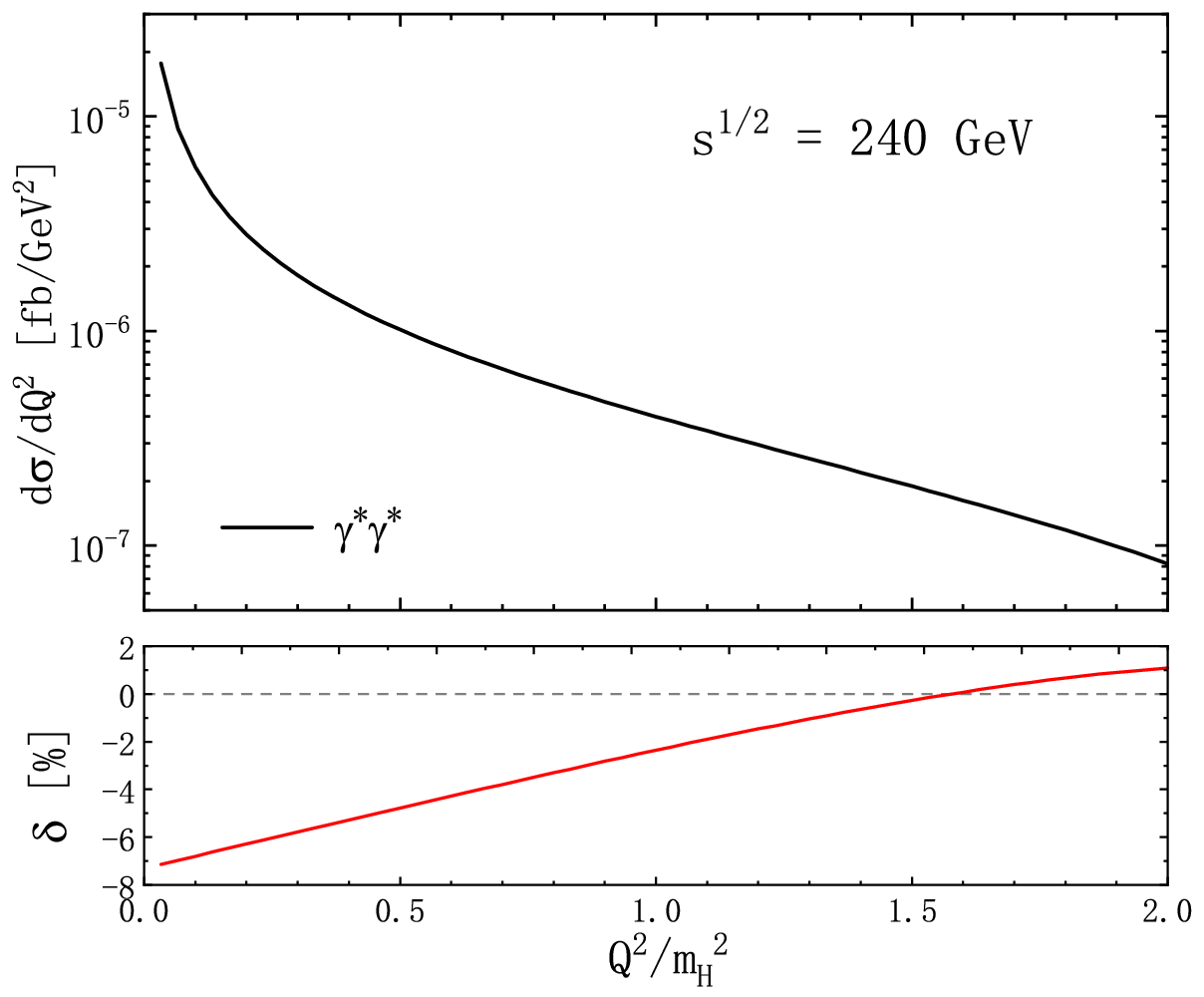}
  \caption{The upper panel plots $d\sigma/dQ^2$ integrated over the allowed $K^2$ range. 
  The lower panel plots the relative deviation of the single-virtual approximation ($K^2 = 0$) from the full result: $\delta (Q^2) = d\sigma_{\gamma^\ast \gamma}/d\sigma_{\gamma^\ast \gamma^\ast}-1$.
  Dashed line denotes $\delta = 0$.}
  \label{fig:CS_InteK2_vs K20}
\end{figure}

\begin{figure}[htbp]
  \centering
  \includegraphics[width=0.48\textwidth]{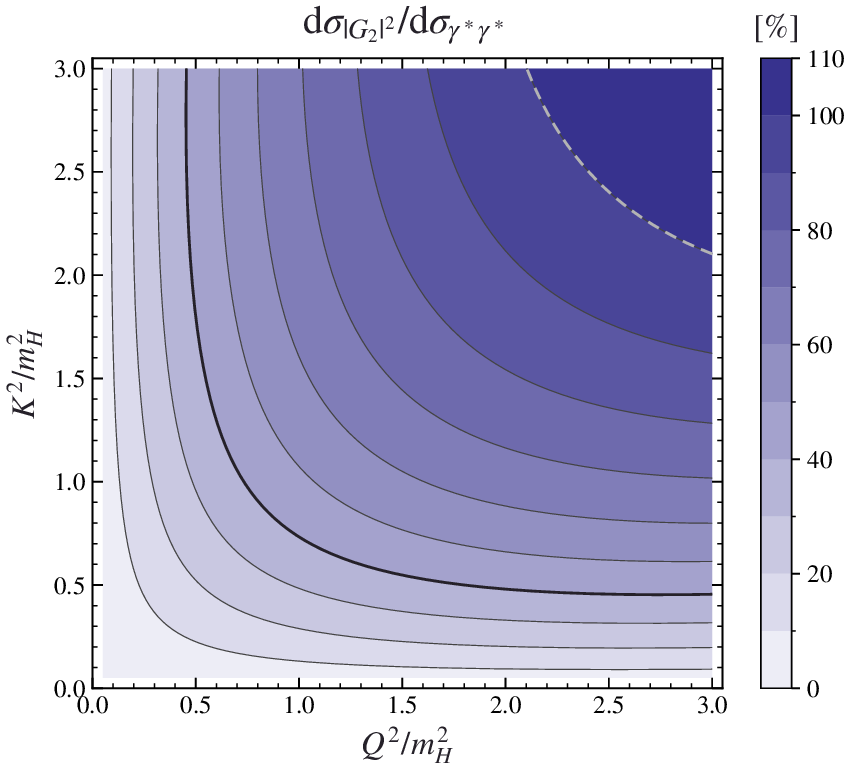}
  \caption{Ratio $\mathrm{d}\sigma_{|G_2|^2}/\mathrm{d}\sigma_{\gamma^\ast \gamma^\ast}$ for $e^- e^+ \to e^- e^+ H$ via $\gamma^\ast \gamma^\ast$ fusion at $\sqrt{s} = 400~\mathrm{GeV}$.
  The numerator is the $|G_2|^2$ contribution to the double-differential cross section.
  The denominator is the full result, including $|G_1|^2$ and $|G_2|^2$ terms and the interference term $\operatorname{Re}(G_1^\ast G_2)$ [see Eq.~\eqref{amp_squared}].
  Thick black and gray dashed curves indicate $40 \%$ and $G_1 = 0$ contours, respectively.}
  \label{fig:G2_vs_total}
\end{figure}

\begin{figure*}[htbp]
  \centering
  \includegraphics[width=0.45\textwidth]{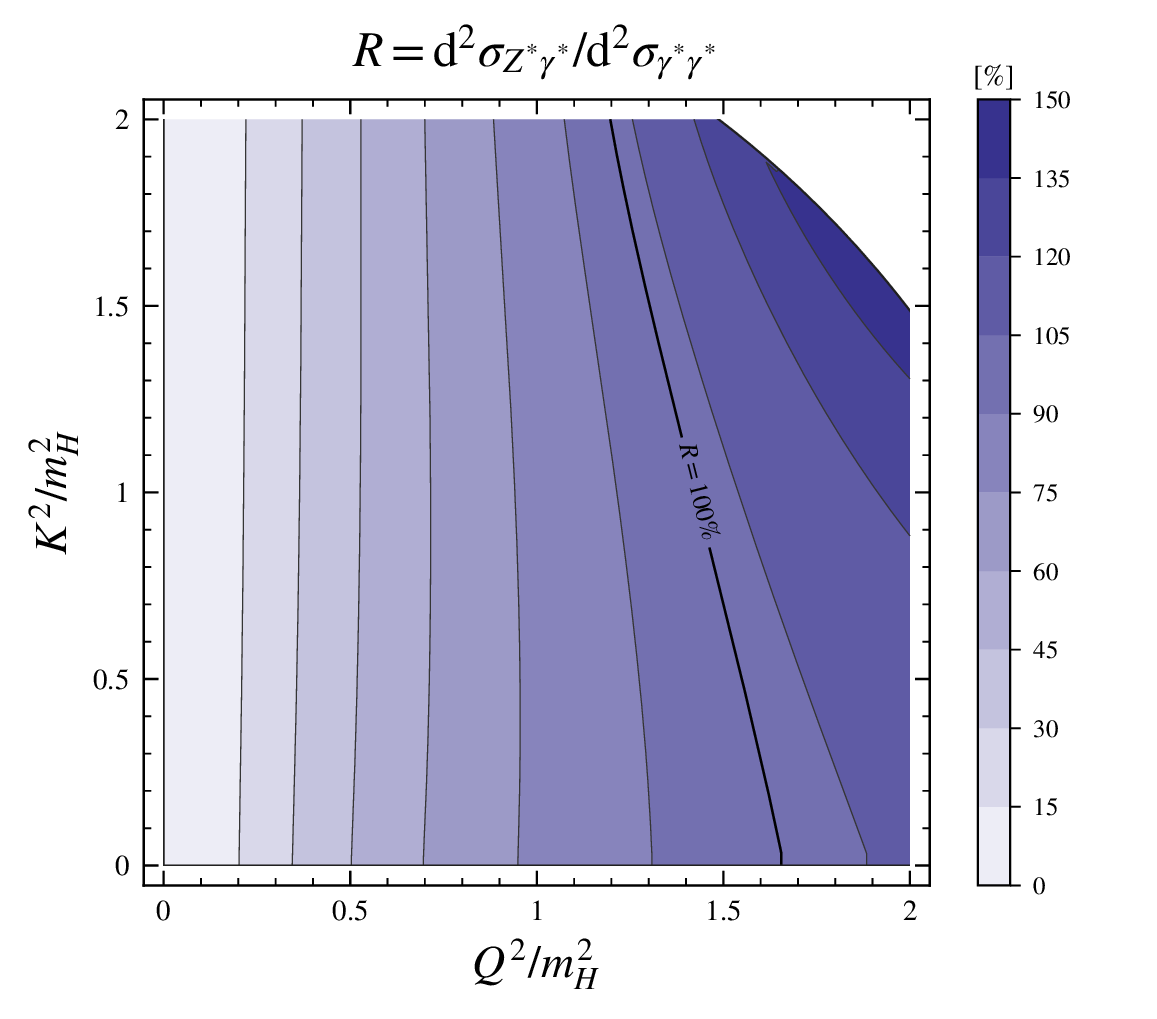}
  \includegraphics[width=0.45\textwidth]{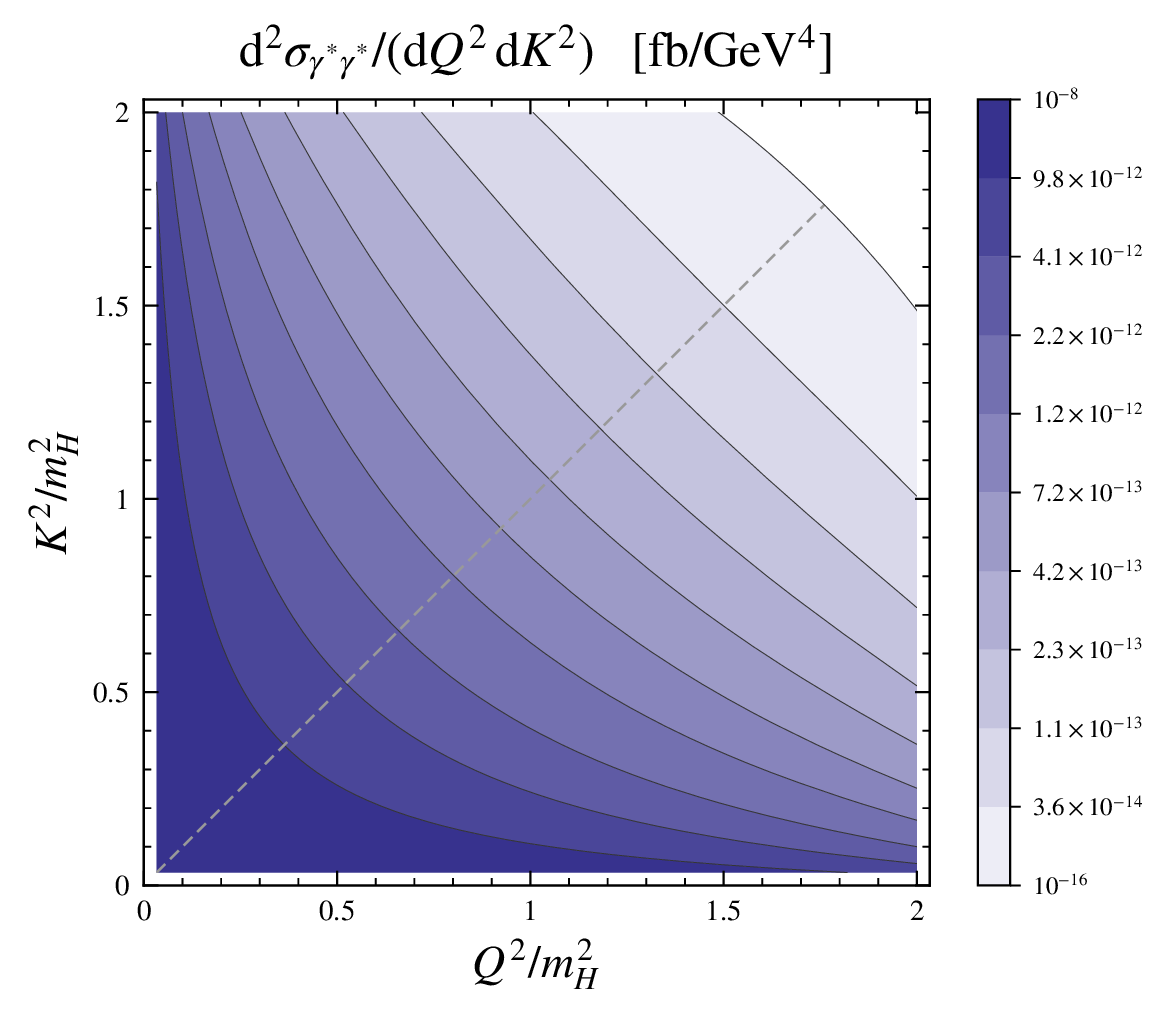}
  \caption{Comparison of $Z^\ast \gamma^\ast$ and $\gamma^\ast \gamma^\ast$ fusion in $e^- e^+ \to e^- e^+ H$ at $\sqrt{s} = 240~\mathrm{GeV}$.
  The left panel shows the ratio $R = d^2\sigma_{Z^\ast \gamma^\ast}/d^2\sigma_{\gamma^\ast \gamma^\ast}$ as a function of $Q^2/m_H^2$ and $K^2/m_H^2$, while the right panel shows the double-differential cross section $d^2\sigma_{\gamma^\ast \gamma^\ast}/(dQ^2 dK^2)$ as a function of $Q^2/m_H^2$ and $K^2/m_H^2$.
  Black solid contour indicates $R = 100\%$, the gray dashed line marks $Q^2 = K^2$. 
  Blank area in the upper-right corner of each panel is kinematically forbidden.}
  \label{fig:zr_rr doub}
\end{figure*}

To evaluate how the TFFs affect the production cross section, we present predictions for $e^- e^+ \to e^- e^+ H$ via $\gamma^\ast \gamma^\ast$ fusion. 

Fig.~\ref{fig:CS_InteK2_vs K20} illustrates the influence of the second photon virtuality $K^2$ on the inclusive $Q^2$ spectrum at $\sqrt{s} = 240~\mathrm{GeV}$. 
The upper panel shows $d\sigma_{\gamma^\ast \gamma^\ast}/dQ^2$, obtained by integrating over the allowed $K^2$ range. 
For comparison, we also calculate the spectrum in the single-virtual approximation, $d\sigma_{\gamma^\ast \gamma}/dQ^2$, by retaining only $F_1(Q^2,0)\mathcal{T}_1^{\mu \nu}(q, k)$ in the hard vertex.
The lower panel shows the relative deviation from the full result $\delta (Q^2) = d\sigma_{\gamma^\ast \gamma}/d\sigma_{\gamma^\ast \gamma^\ast} - 1$. 
We see that the approximation underestimates the cross section at small $Q^2/m_H^2$, where the full spectrum is largest. 
Notably, the deviation is evident in the ranges considered and changes sign as $Q^2$ increases. 
Therefore, $K^2$ effects in the hard vertex strongly modify the shape of the $Q^2$ spectrum.
This can quantify the bias in the single-virtual predicted spectrum and provide a basis for extracting the TFF more accurately from single tagging measurements. 

Fig.~\ref{fig:TRans_FF_double} identifies that $G_2$ remains sizable in regions where $G_1$ is strongly suppressed. 
To quantify the relative influence of the $|G_2|^2$ in the differential cross section, we plot the ratio $\mathrm{d}\sigma_{|G_2|^2}/\mathrm{d}\sigma_{\gamma^\ast \gamma^\ast}$ in Fig.~\ref{fig:G2_vs_total} for $e^- e^+ \to e^- e^+ H$ via $\gamma^\ast \gamma^\ast$ fusion at $\sqrt{s} = 400~\mathrm{GeV}$. 
We observe that the ratio grows as both virtualities increase. 
Near the $40 \%$ contour, the $|G_2|^2$ and $|G_1|^2$ contributions are comparable, and the $|G_2|^2$ term begins to dominate at larger virtualities. 
On the $G_1 = 0$ contour, the $|G_1|^2$ and interference terms both vanish, leaving the differential cross section solely determined by $|G_2|^2$. 
We notice that the ratio exceeds $100\%$ in the upper-right region of the plot, because the destructive interference cancels the $|G_1|^2$ contribution and thus the full cross section falls below that of $|G_2|^2$.
Therefore, the differential cross section is very sensitive to $|G_2|^2$ for ratio $\gtrsim 40 \%$ where $G_1$ is strongly suppressed.
This region could thus constrain $G_2$ which is absent in the strictly single-virtual limit.

As discussed in Sec.~\ref{Virtual Zr fusion}, the competing process $Z^\ast \gamma^\ast$ fusion produces the same final state as $\gamma^\ast \gamma^\ast$ fusion. 
To estimate its influence on the extraction of the TFFs, we compare the double-differential cross sections for these two channels over the same phase space at $\sqrt{s} = 240~\mathrm{GeV}$. 
The left panel of Fig.~\ref{fig:zr_rr doub} visualizes the ratio $R = \mathrm{d}^2\sigma_{Z^\ast \gamma^\ast}/\mathrm{d}^2\sigma_{\gamma^\ast \gamma^\ast}$ as a function of $Q^2/m_H^2$ and $K^2/m_H^2$, while the right panel shows the $\gamma^\ast \gamma^\ast$ fusion cross section $d^2\sigma_{\gamma^\ast \gamma^\ast}/(\mathrm{d}Q^2\,dK^2)$.
In the left panel, $R$ primarily increases with $Q^2$ and generally exceeds $100 \%$ for $Q^2/m_H^2 \gtrsim 1.5$. 
Its dependence on $K^2$ becomes more pronounced for $Q^2/m_H^2 \gtrsim 1$, where $R$ also tends to increase with $K^2$. 
The right panel shows that the two-photon distribution $\mathrm{d}^2\sigma_{\gamma^\ast \gamma^\ast}/(\mathrm{d}Q^2\,\mathrm{d}K^2)$ is largest when both virtualities are small. 
Consequently, $\gamma^\ast \gamma^\ast$ fusion generally overtakes $Z^\ast\gamma^\ast$ fusion for $Q^2/m_H^2 \lesssim 1.5$, while $Z^\ast \gamma^\ast$ fusion dominates the region for $R > 100\%$. 
This behavior follows from the mass-squared term in the $Z$-boson propagator suppresses $R$ at small $Q^2$ through the factor $[Q^2 / (Q^2 + m_Z^2)]^2$.
Therefore, the TFFs of Higgs boson via $\gamma^\ast \gamma^\ast$ fusion is favorable at $e^-e^+$ collider.

\begin{figure}[htbp]
  \centering
  \includegraphics[width=0.45\textwidth]{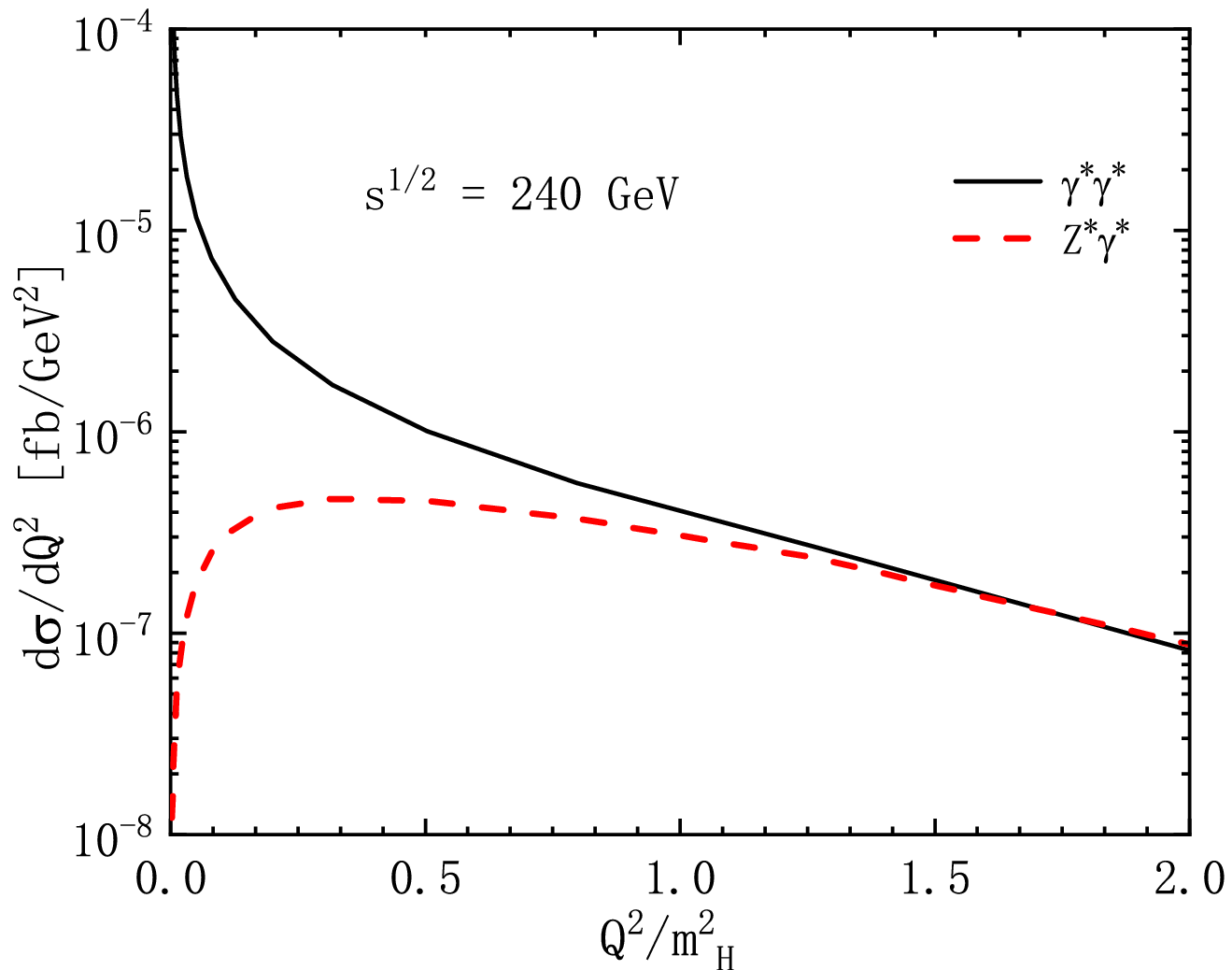}
  \caption{Differential cross sections for the Higgs production as a function of $Q^2/m_H^2$ at $\sqrt{s} = 240~\mathrm{GeV}$, where $K^2$ is integrated over kinematical region.
  Black solid and red dashed curves represent $\gamma^\ast \gamma^\ast$ and $Z^\ast \gamma^\ast$ fusion, respectively.}
  \label{fig:zr_rr Inte}
\end{figure}

\begin{figure}[htbp]
  \centering
  \includegraphics[width=0.45\textwidth]{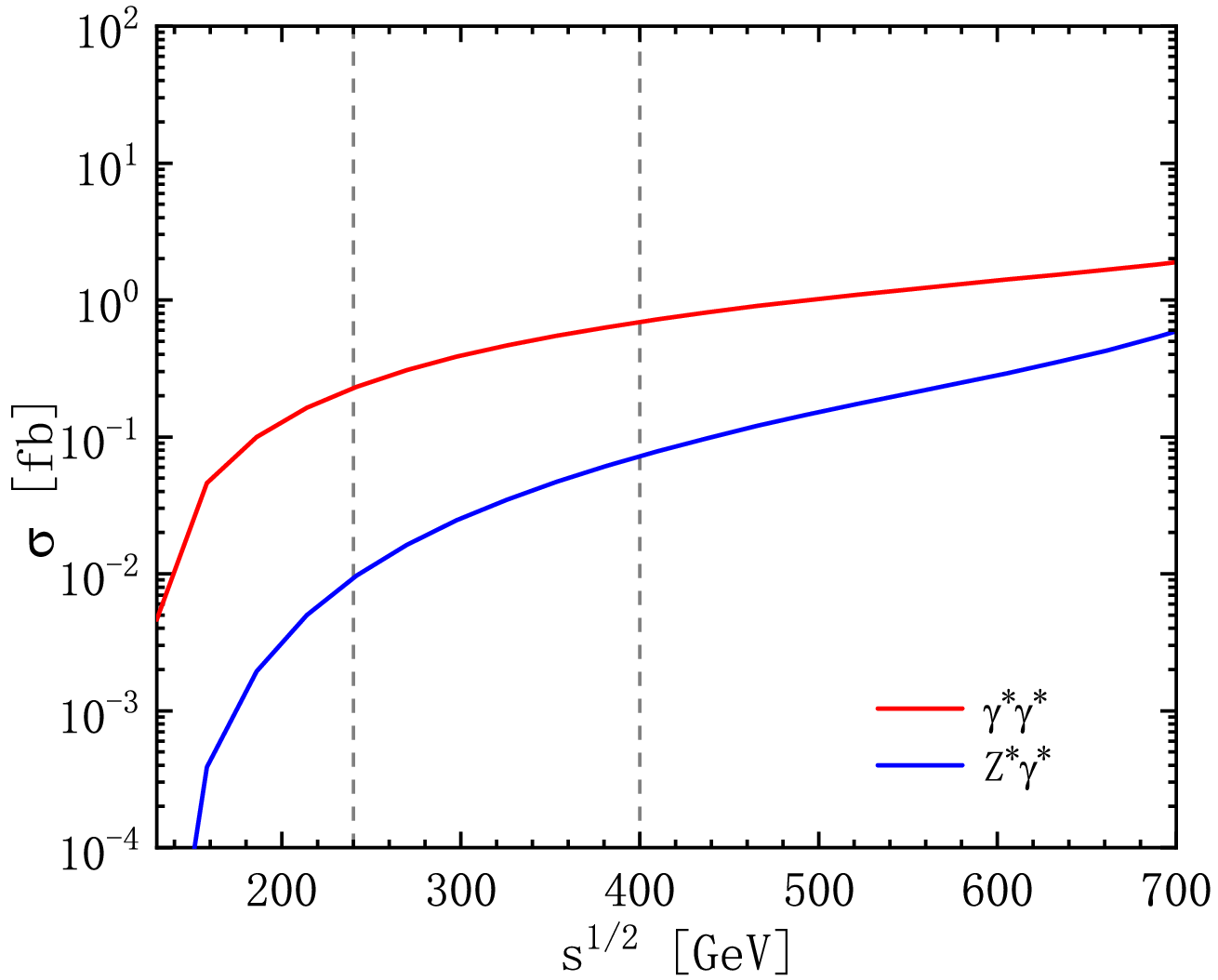}
  \caption{Total cross section for $e^- e^+ \to e^- e^+ H$ which originates from $\gamma^\ast \gamma^\ast$ ($Z^\ast \gamma^\ast$) fusion as a function of the CMS energy $\sqrt{s}$.
  Red and blue curves correspond to the contributions from $\gamma^\ast \gamma^\ast$ fusion and $Z^\ast \gamma^\ast$ fusion, respectively.
  Gray dashed lines indicate $\sqrt{s} = 240~\mathrm{GeV}$ and $400~\mathrm{GeV}$, respectively.}
  \label{fig:zr_rr s}
\end{figure}

To further identify the $Q^2$ range in which the $\gamma^\ast \gamma^\ast$ fusion dominates, and compare to the existing results of single tagging situation,
we integrate both fusion channels over $K^2$ in Fig.~\ref{fig:zr_rr Inte}.
We see that the $Z^\ast \gamma^\ast$ fusion still gives much less contribution to $d\sigma/dQ^2$ than the $\gamma^\ast \gamma^\ast$ fusion  in the forward region where $Q^2/m_H^2$ is smaller than 1.
This behaviour agrees qualitatively with the single-virtual results for $e^-\gamma \to e^- H$ obtained by N. Watanabe et al.~\cite{Watanabe:2013ria, Watanabe:2014xaa}.
Fig.~\ref{fig:zr_rr s} shows the energy dependence of the total cross sections for $e^- e^+ \to e^- e^+ H$ via $\gamma^\ast \gamma^\ast$ and $Z^\ast \gamma^\ast$ fusions, respectively. 
Two-photon fusion dominates throughout the energy range shown.
At $\sqrt{s} = 240$ and $400~\mathrm{GeV}$, the total cross sections of $\gamma^\ast \gamma^\ast$ fusion are approximately $0.24$ and $0.7~\mathrm{fb}$, respectively, qualitatively agree with Refs.~\cite{Boyko:2021dml, Sjostrand:2007gs}.
The corresponding ratios $\sigma_{Z^\ast \gamma^\ast}/\sigma_{\gamma^\ast \gamma^\ast}$ are $4.1 \%$ and $10.5 \%$.
The CEPC and FCC-ee are therefore well suited to studying $\gamma^\ast \gamma^\ast \to H$. 

Furthermore, the equivalent-photon approximation (EPA) is commonly used to describe two-photon Higgs production in single tagging measurements at $e^+ e^-$ colliders~\cite{Brodsky:1971vm, Budnev:1975poe}. 
And then the corresponding cross section factorizes into two different parts: the flux of quasi-real photons and real-virtual photon fusion cross section.
The cost of this simplicity is the underestimation of the cross section in certain specific kinematics, the loss of information on the initial particle scattering angle, and missing the deep virtual scattering behaviour of the cross section when one of the photons has a large virtuality. 
See Refs.~\cite{Brodsky:1971vm, Budnev:1975poe, Zhu:2015qoz, Ma:2018zzq, Ma:2019mwr, Ma:2021wsi, Ma:2022rfl, Ma:2021lgv} and the references therein.
The present study permits in a natural manner one to estimate the validity range of EPA and its accuracy.
In future work, we will compare the EPA and exact predictions for $d\sigma/dQ^2$ under identical tagging and anti-tagging cuts to quantify the accuracy of the approximation across the $Q^2$ spectrum.

\section{Summary and conclusions}
\label{Summary and conclusions}

We have investigated the SM Higgs boson production through the fusion of two virtual photons in electron-positron collisions.
The top-quark and W-boson one-loop contributions to the transition amplitude for $\gamma^\ast \gamma^\ast\to H$ were calculated and they were expressed in analytical form.
Using the leptonic density matrices and the exact three-body phase space, we derived the differential cross section for $e^-e^+\to e^-e^+H$.
Analytical results for the transition form factors considering two off-shell photons, $G_1(Q^2, K^2)$ and $G_2(Q^2, K^2)$, are obtained in terms of the scalar Passarino-Veltman functions.
Our results reproduce the known $\gamma^\ast \gamma\to H$ TFF in the single-virtual limit~\cite{Watanabe:2014xaa, Watanabe:2013ria} and the standard one-loop decay width for $H \to \gamma \gamma$ when both photons are on shell~\cite{Djouadi:2005gi, Davies:2021zbx}. 
We also derived the differential cross section for the competing $Z^\ast \gamma^\ast$ fusion channel to assess its impact on the extraction of the TFFs. 
We find that the doubly virtual form factors reveal new features that are inaccessible in the single-virtual limit.

We explicitly visualized the two-virtuality behaviours of Higgs TFFs $G_1$, $G_2$ and those of differential cross sections, which significantly differ from the existing single-virtual case in Refs.~\cite{Watanabe:2013ria, Watanabe:2014xaa}.
Both $G_1$ and $G_2$ depend on how the virtuality is shared between the photons.
$G_2$ takes over $G_1$ in parts of the doubly virtual region as quantified by the double-differential cross section.
This may provide a basis for constraining $G_2$ from the doubly virtual distribution.
And the prediction is based on SM about the behazion form factor of the Higgs boson.
Any deviation of this doubly virtual dependence may suggest a possible signature of the new physics beyond SM.
On the other hand, retaining the finite virtuality $K^2$ modifies the $Q^2$ dependence of the TFFs and hence the shape of the $d\sigma/dQ^2$ spectrum in single-virtual predictions used in single tagging analyses.
This can quantify the bias introduced by the single-virtual predicted spectrum.
Moreover, we identified the double-virtual region $Q^2/m_H^2 \lesssim 1.5$ where $\gamma^\ast \gamma^\ast$ fusion generally dominates over the competing $Z^\ast \gamma^\ast$ channel.
After integration over $K^2$, $\gamma^\ast \gamma^\ast$ fusion remains the dominant contribution to $d\sigma/dQ^2$ for $Q^2/m_H^2 \lesssim 1$, this trend agrees with earlier single-virtual results~\cite{Watanabe:2013ria, Watanabe:2014xaa}.
The low-$Q^2$ region is therefore favorable for extracting the TFFs.
Finally, the total cross section for $\gamma^\ast \gamma^\ast$ fusion exceeds that for $Z^\ast \gamma^\ast$ fusion throughout the energy range considered.

The study may guide the extraction of the doubly virtual Higgs transition form factors from the joint $Q^2$ and $K^2$ distribution and help quantify the bias from the single-virtual approximation in single tagging analyses.

\section*{ACKNOWLEDGMENTS}

This work is supported in part by the National Natural Science Foundation of China (Grant Nos.12305092, 12233006 and 12305088), by the Xingdian Talent Support Program for Youth Project, and by the Yunnan Fundamental Research Projects (grant NO. 202401AU070206).
Hao Liu is supported by the Scientific Research and Innovation Project of Postgraduate Students in the Academic Degree of Yunnan University (grant No. KC-242410212).
Ke-Ran Lu is supported by the College Students' Innovation and Entrepreneurship Training Project of Yunnan University (grant No. S202510673146).


\begin{widetext}
\appendix
\section{Feynman Rules}
\label{Feynman_rules}

The $W$- and $Z$-boson propagators in unitary gauge are
\begin{align}\label{Feyn_propagator}
\frac{-i}{q^2 - m_W^2} \left( g_{\mu\nu} - \frac{q_\mu q_\nu}{m_W^2} \right), \quad
\frac{-i}{q^2 - m_Z^2} \left( g_{\mu\nu} - \frac{q_\mu q_\nu}{m_Z^2} \right).\displaybreak[0]
\end{align}

The Feynman rules for the vertices are
\begin{align}\label{Feyn_vertices}
e \cdot e \cdot \gamma ~\text{vertex} &: -i e \gamma_\mu,\displaybreak[0]\\
\displaybreak[0]\nonumber\\
e \cdot e \cdot Z ~\text{vertex}      &: i \frac{g}{4 \cos\theta_W}\gamma_\mu(f_{Ze} + \gamma_5) \quad \text{with} \quad f_{Ze} = -1 + 4\sin^2\theta_W,\displaybreak[0]\\
\displaybreak[0]\nonumber\\
t \cdot t \cdot \gamma ~\text{vertex} &: i e Q_t \gamma_\mu,\displaybreak[0]\\
\displaybreak[0]\nonumber\\
t \cdot t \cdot Z ~\text{vertex}      &: i \frac{g}{4 \cos\theta_W}\gamma_\mu[f_{Zt} - \gamma_5] \quad \text{with} \quad f_{Zt} = 1 - \frac{8}{3}\sin^2\theta_W,\displaybreak[0]\\
\displaybreak[0]\nonumber\\
t \cdot t \cdot H ~\text{vertex}      &: -i \frac{gm_t}{2m_W},\displaybreak[0]\\
\displaybreak[0]\nonumber\\
W \cdot W \cdot H ~\text{vertex}      &: i g m_W g_{\mu\nu},\displaybreak[0]\\
\displaybreak[0]\nonumber\\
A_\mu(k_1) \cdot W^+_\nu(k_2) \cdot W^-_\lambda(k_3) ~\text{vertex} &: -i e[(k_1 - k_2)_\lambda g_{\mu\nu} + (k_2 - k_3)_\mu g_{\nu\lambda} + (k_3 - k_1)_\nu g_{\lambda\mu}],\displaybreak[0]\\
\displaybreak[0]\nonumber\\
Z_\mu(k_1) \cdot W^+_\nu(k_2) \cdot W^-_\lambda(k_3) ~\text{vertex} &: -i g \cos\theta_W[(k_1 - k_2)_\lambda g_{\mu\nu} + (k_2 - k_3)_\mu g_{\nu\lambda} + (k_3 - k_1)_\nu g_{\lambda\mu}],\displaybreak[0]\\
\displaybreak[0]\nonumber\\
A_\mu \cdot A_\nu \cdot W^+_\alpha \cdot W^-_\beta ~\text{vertex}   &: -i e^2 [2 g_{\mu\nu} g_{\alpha\beta} - g_{\mu\alpha} g_{\nu\beta} - g_{\mu\beta} g_{\nu\alpha}],\displaybreak[0]\\
\displaybreak[0]\nonumber\\
A_\mu \cdot Z_\nu \cdot W^+_\alpha \cdot W^-_\beta ~\text{vertex}   &: -i e g \cos\theta_W[2 g_{\mu\nu} g_{\alpha\beta} - g_{\mu\alpha} g_{\nu\beta} - g_{\mu\beta} g_{\nu\alpha}].\displaybreak[0]
\end{align}

\section{Passarino--Veltman two- and three-point integrals}
\label{PV-Integral}

The scalar two- and three-point integrals which appeared in Sec.~\ref{Gen_form} can be defined as
\begin{align}
B_0(p^2; m_1^2, m_2^2) &\equiv \frac{(2\pi\mu)^{4-n}}{i\pi^2} \int \frac{d^n k}{[k^2 - m_1^2][(k+p)^2 - m_2^2]},\label{B0-PV-def}\displaybreak[0]\\
\displaybreak[0]\nonumber\\
C_0(p_1^2, p_2^2, p_3^2; m_1^2, m_2^2, m_3^2) &\equiv \frac{(2\pi\mu)^{4-n}}{i\pi^2} \int \frac{d^n k}{[k^2 - m_1^2][(k+p_1)^2 - m_2^2][(k+p_1+p_2)^2 - m_3^2]},\displaybreak[0]\label{C0-PV-def}
\end{align}
where $n = 4 - 2\epsilon$ and $\mu$ is the mass scale of dimensional regularization.
For the scalar three-point function ($C_0$), momentum conservation requires $p_1 + p_2 + p_3 = 0$.

We introduce the following dimensionless parameters: 
\begin{align}\label{para_pv}
\rho_{qt} &\equiv \frac{Q^2}{4 m_t^2},       & \rho_{kt} &\equiv \frac{K^2}{4 m_t^2},          & \tau_t    &\equiv \frac{4 m_t^2}{m_H^2},\displaybreak[0]\\
\displaybreak[0]\nonumber\\
\rho_{qW} &\equiv \frac{Q^2}{4m_W^2},        & \rho_{kW} &\equiv \frac{K^2}{4m_W^2},           & \tau_W    &\equiv \frac{4 m_W^2}{m_H^2},\displaybreak[0]\\
\displaybreak[0]\nonumber\\
\rho_h    &\equiv \sqrt{1-\tau_t},    & \rho_1    &\equiv \sqrt{1 + \frac{1}{\rho_{qt}}}, & \rho_2 &\equiv \sqrt{1 + \frac{1}{\rho_{kt}}},\displaybreak[0]\\
\displaybreak[0]\nonumber\\
x_h       &\equiv 4 \left(\frac{1}{\tau_t} + \rho_{qt} + \rho_{kt}\right), & x_1       &\equiv -4 \left(\frac{1}{\tau_t} + \rho_{qt} - \rho_{kt}\right),   & x_2    &\equiv -4 \left(\frac{1}{\tau_t} - \rho_{qt} + \rho_{kt}\right),\displaybreak[0]\\
\displaybreak[0]\nonumber\\
\lambda_T &\equiv \frac{\sqrt{\lambda(m_H^2,Q^2,K^2)}}{m_t^2}.\displaybreak[0]
\end{align}
they satisfy the kinematical constraints: $m_H^2<4m_t^2$, $m_H^2<4m_W^2$, $\rho_{qt} > 0$, and $\rho_{kt} > 0$.

The differences of the scalar two-point integrals $B_0$ are given by 
\begin{align}
\label{B0difft}
B_0(m_H^2; m_t^2, m_t^2) - B_0(-Q^2; m_t^2, m_t^2)
&= -2 \sqrt{\tau_t - 1} \arcsin\left(\sqrt{\frac{1}{\tau_t}}\right) + \sqrt{1 + \frac{1}{\rho_{qt}}} \log\left(\frac{\sqrt{1 + \rho_{qt}} + \sqrt{\rho_{qt}}}{\sqrt{1 + \rho_{qt}} - \sqrt{\rho_{qt}}}\right),\displaybreak[0]\\
\displaybreak[0]\nonumber\\
B_0(m_H^2; m_t^2, m_t^2) - B_0(-K^2; m_t^2, m_t^2)
&= -2 \sqrt{\tau_t - 1} \arcsin\left(\sqrt{\frac{1}{\tau_t}}\right) + \sqrt{1 + \frac{1}{\rho_{kt}}} \log\left(\frac{\sqrt{1 + \rho_{kt}} + \sqrt{\rho_{kt}}}{\sqrt{1 + \rho_{kt}} - \sqrt{\rho_{kt}}}\right).\displaybreak[0]\\
\displaybreak[0]\nonumber\\
\label{B0diffW}
B_0(-Q^2; m_W^2, m_W^2) - B_0(0; m_W^2, m_W^2)
&= 2 - \sqrt{1 + \frac{1}{\rho_{qW}}} \log \left( \frac{\sqrt{1+\rho_{qW}} + \sqrt{\rho_{qW}}}{\sqrt{1+\rho_{qW}} - \sqrt{\rho_{qW}}} \right),\displaybreak[0]\\
\displaybreak[0]\nonumber\\
B_0(-K^2; m_W^2, m_W^2) - B_0(0; m_W^2, m_W^2)
&= 2 - \sqrt{1 + \frac{1}{\rho_{kW}}} \log \left( \frac{\sqrt{1+\rho_{kW}} + \sqrt{\rho_{kW}}}{\sqrt{1+\rho_{kW}} - \sqrt{\rho_{kW}}} \right),\displaybreak[0]\\
\displaybreak[0]\nonumber\\
B_0(m_H^2; m_W^2, m_W^2) - B_0(0; m_W^2, m_W^2)
&= 2 - 2\sqrt{\tau_W - 1} \arcsin \left( \sqrt{\frac{1}{\tau_W}} \right).\displaybreak[0]
\end{align}

The scalar three-point integral $C_0$ for the top-quark loop are given below 
\begin{align}\label{C0PV}
C_0(m_H^2, -Q^2, -K^2; m_t^2, m_t^2, m_t^2)
=& \frac{1}{m_t^2 \lambda_T} \Biggl\{ 2 \operatorname{Re} \Biggl[ \operatorname{Li}_2 \left( \frac{x_h - \lambda_T}{x_h + \lambda_T \rho_h}\right) - \operatorname{Li}_2 \left(\frac{x_h + \lambda_T}{x_h + \lambda_T \rho_h} \right) \Biggr] + \operatorname{Li}_2 \left(\frac{x_1 - \lambda_T}{x_1 - \lambda_T \rho_1}\right)\displaybreak[0]\nonumber\\
&- \operatorname{Li}_2 \left(\frac{x_1 + \lambda_T}{x_1 - \lambda_T \rho_1}\right) + \operatorname{Li}_2 \left(\frac{x_1 - \lambda_T}{x_1 + \lambda_T \rho_1}\right) - \operatorname{Li}_2 \left(\frac{x_1 + \lambda_T}{x_1 + \lambda_T \rho_1}\right)\displaybreak[0]\nonumber\\
&+ \operatorname{Li}_2 \left(\frac{x_2 - \lambda_T}{x_2 - \lambda_T \rho_2}\right) - \operatorname{Li}_2 \left(\frac{x_2 + \lambda_T}{x_2 - \lambda_T \rho_2}\right) + \operatorname{Li}_2 \left(\frac{x_2 - \lambda_T}{x_2 + \lambda_T \rho_2}\right)\displaybreak[0]\nonumber\\
&- \operatorname{Li}_2 \left(\frac{x_2 + \lambda_T}{x_2 + \lambda_T \rho_2}\right)\Biggr\},\displaybreak[0]\\
\displaybreak[0]\nonumber\\
C_0(m_H^2, -Q^2, 0; m_t^2, m_t^2, m_t^2)
=& -\frac{2}{m_H^2 + Q^2} \left[ \operatorname{arsinh}^2 \left(\sqrt{\rho_{qt}}\right) + \arcsin^2 \left(\sqrt{\frac{1}{\tau_t}}\right)\right]\displaybreak[0]\\
\displaybreak[0]\nonumber\\
C_0(m_H^2, 0, 0; m_t^2, m_t^2, m_t^2)
=& -\frac{2}{m_H^2} \arcsin^2 \left(\sqrt{\frac{1}{\tau_t}}\right).\displaybreak[0]
\end{align}
The corresponding three-point integral for the $W$-boson loop can be obtained by making the replacement: $(m_t, \tau_t, \rho_{qt}, \rho_{kt}) \to (m_W, \tau_W, \rho_{qW}, \rho_{kW})$.

\section{Coefficients of W-loop contributions $S_{1}^{(W)}$ and $S_{2}^{(W)}$}
\label{Coffs_W}
This appendix lists the coefficients entering the W-boson loop contributions. 
We derived these coefficients in unitary gauge. 

The explicit expressions for the coefficients of $S_{1}^{(W)}$ [Eq.~\eqref{S1W}] are
\begin{align}
N_0^{(1)} =
&+ 36 m_W^4 (6 m_W^2 + m_H^2) + (Q^2 + K^2)(36 m_W^4  + 18 m_H^2 m_W^2 - 2 Q^2 K^2) + Q^2 K^2(9 m_H^2 - 26 m_W^2),\displaybreak[0]\\
\displaybreak[0]\nonumber\\
N_1^{(1)} =
&- 72 Q^2 (Q^2 - K^2) m_W^6 - 72 Q^2 m_H^2 m_W^6 - 12 Q^6 m_W^4 + 8 K^6 m_W^4 - 24 Q^4 m_H^2 m_W^4 + 16 K^4 m_H^2 m_W^4\displaybreak[0]\nonumber\\
&- 4 Q^2 K^4 m_W^4 - 12 Q^2 m_H^4 m_W^4 + 8 K^2 m_H^4 m_W^4 + 8 Q^4 K^2 m_W^4 + 16 Q^2 K^2 m_H^2 m_W^4 - 6 Q^6 m_H^2 m_W^2\displaybreak[0]\nonumber\\
&- 6 Q^2 K^6 m_W^2 - 6 Q^4 m_H^4 m_W^2 + 18 Q^4 K^4 m_W^2 - 6 Q^2 K^4 m_H^2 m_W^2 - 12 Q^6 K^2 m_W^2 - 18 Q^4 m_H^2 K^2 m_W^2\displaybreak[0]\nonumber\\
&- 12 Q^2 m_H^4 K^2 m_W^2 + Q^4 K^6 - 2 Q^6 K^4 + 5 Q^4 K^4 m_H^2 + Q^8 K^2 - Q^6 K^2 m_H^2 - 2 Q^4 K^2 m_H^4,\displaybreak[0]\\
\displaybreak[0]\nonumber\\
N_2^{(1)} =
& 72 K^4 m_W^6 + 72 K^2 m_H^2 m_W^6 - 72 Q^2 K^2 m_W^6 - 8 Q^6 m_W^4 + 12 K^6 m_W^4 - 16 Q^4 m_H^2 m_W^4 + 24 K^4 m_H^2 m_W^4 \displaybreak[0]\nonumber\\
&- 8 Q^2 K^4 m_W^4 - 8 Q^2 m_H^4 m_W^4 + 12 K^2 m_H^4 m_W^4 + 4 Q^4 K^2 m_W^4 - 16 Q^2 K^2 m_H^2 m_W^4 + 6 K^6 m_H^2 m_W^2\displaybreak[0]\nonumber\\
&+ 12 Q^2 K^6 m_W^2 + 6 K^4 m_H^4 m_W^2 - 18 Q^4 K^4 m_W^2 + 18 Q^2 K^4 m_H^2 m_W^2 + 6 Q^6 K^2 m_W^2 + 6 Q^4 K^2 m_H^2 m_W^2\displaybreak[0]\nonumber\\
&+ 12 Q^2 K^2 m_H^4 m_W^2 - Q^2 K^8 + 2 Q^4 K^6 + Q^2 K^6 m_H^2 - Q^6 K^4 - 5 Q^4 K^4 m_H^2 + 2 Q^2 K^4 m_H^4,\displaybreak[0]\\
\displaybreak[0]\nonumber\\
N_h^{(1)} =
&+ Q^2 K^2 m_H^6 - 2 (Q^4 + K^4) m_W^2 m_H^4 + Q^2 K^2 (K^2 + Q^2) m_H^4 - 4 (Q^2 + K^2) m_W^4 m_H^4 - 2 Q^2 K^2 m_W^2 m_H^4\displaybreak[0]\nonumber\\
&- 2 (Q^6 + K^6) m_W^2 m_H^2 - 8 (Q^4 + K^4) m_W^4 m_H^2 + 4 Q^2 K^2 (K^2 + Q^2) m_W^2 m_H^2 - 24 (Q^2 + K^2) m_W^6 m_H^2\displaybreak[0]\nonumber\\
&- 4 (Q^6 + K^6) m_W^4 - 24 (Q^4 + K^4) m_W^6 + 4 Q^2 K^2 (K^2 + Q^2) m_W^4 + 48 Q^2 K^2 m_W^6,\displaybreak[0]\\
\displaybreak[0]\nonumber\\
N_C^{(1)} =
&+ 24 m_H^4 m_W^8 - 12 m_H^6 m_W^6 + 24 (Q^4 + K^4) m_W^8 + 48 (Q^2 + K^2) m_H^2 m_W^8 - 48 Q^2 K^2 m_W^8\displaybreak[0]\nonumber\\
&- 12 (Q^6 + K^6) m_W^6 - 36 (Q^4 + K^4)m_H^2 m_W^6 - 36 (K^2 + Q^2) m_H^4 m_W^6 + 12 Q^2 K^2 (Q^2 + K^2) m_W^6\displaybreak[0]\nonumber\\
&- 4 (Q^8 + K^8) m_W^4 - 10 (Q^6 + K^6) m_H^2 m_W^4 + 10 Q^2 K^2 (K^4 + Q^4) m_W^4 - 8 (Q^4 + K^4) m_H^4 m_W^4 \displaybreak[0]\nonumber\\
&- 12 Q^4 K^4 m_W^4 - 2 (Q^2 + K^2 ) m_H^6 m_W^4 + 2 Q^2 K^2 (Q^2 + K^2) m_H^2 m_W^4 - 2 Q^2 K^2 m_H^4 m_W^4\displaybreak[0]\nonumber\\
&- Q^2 K^2 (K^4 + Q^4) m_H^2 m_W^2 + 4 Q^4 K^4 m_H^2 m_W^2 - Q^2 K^2 m_H^6 m_W^2 + Q^4 K^4 m_H^4.\displaybreak[0]
\end{align}

The explicit expressions for the coefficients of $S_{2}^{(W)}$ [Eq.~\eqref{S2W}] are
\begin{align}
N_0^{(2)} =
&+ 432 m_W^6 + m_H^2 m_W^2 (72 m_W^2 + 22 m_H^2) + (Q^2 + K^2) (72 m_W^4 + m_H^4 + 80 m_H^2 m_W^2)\displaybreak[0]\nonumber\\
&+ 2 (Q^4 + K^4) (11 m_W^2 +  m_H^2) - Q^2 K^2 (8 m_W^2 - 22 m_H^2 + K^2 + Q^2) + Q^6 + K^6,\displaybreak[0]\\
\displaybreak[0]\nonumber\\
N_1^{(2)} =
&- 8 m_W^4 m_H^8 - Q^4 m_H^8 + 18 Q^2 m_W^2 m_H^8 - 4 Q^6 m_H^6 + 72 Q^4 m_W^2 m_H^6 + 16 Q^2 m_W^4 m_H^6 - 32 K^2 m_W^4 m_H^6\displaybreak[0]\nonumber\\
&+ 8 Q^4 K^2 m_H^6 + 96 Q^2 K^2 m_W^2 m_H^6 - 6 Q^8 m_H^4 + 12 Q^6 m_W^2 m_H^4 - 48 (Q^4 + K^4) m_W^4 m_H^4 + 18 Q^4 K^4 m_H^4 \displaybreak[0]\nonumber\\
&+ 156 Q^2 K^4 m_W^2 m_H^4 + 288 Q^2 m_W^6 m_H^4 - 16 Q^6 K^2 m_H^4 + 96 Q^4 K^2 m_W^2 m_H^4 + 112 Q^2 K^2 m_W^4 m_H^4\displaybreak[0]\nonumber\\
&- 4 Q^{10} m_H^2 - 48 Q^4 (Q^4 - K^4) m_W^2 m_H^2 - 176 Q^6 m_W^4 m_H^2 - 32 K^6 m_W^4 m_H^2 + 8 Q^4 K^6 m_H^2\displaybreak[0]\nonumber\\
&+ 24 Q^2 K^2 (4 K^4 - 3 Q^4) m_W^2 m_H^2 - 288 Q^4 m_W^6 m_H^2 + 16 Q^6 K^4 m_H^2  + 176 Q^2 K^4 m_W^4 m_H^2 - 20 Q^8 K^2 m_H^2\displaybreak[0]\nonumber\\
&+ 128 Q^4 K^2 m_W^4 m_H^2 + 576 Q^2 K^2 m_W^6 m_H^2 - Q^{12} - 6 Q^{10} m_W^2 - 104 Q^8 m_W^4 - 8 K^8 m_W^4 - Q^4 K^8\displaybreak[0]\nonumber\\
&+ 18 Q^2 K^8 m_W^2 - 576 Q^6 m_W^6 + 80 Q^2 K^6 m_W^4 - 6 Q^8 K^4 + 60 Q^6 K^4 m_W^2 + 48 Q^4 K^4 m_W^4\displaybreak[0]\nonumber\\
&+ 288 Q^2 K^2 (K^2 + Q^2) m_W^6 + 4 Q^{6} K^2 (Q^{4} + K^4) - 24 Q^4 K^6 m_W^2 - 48 Q^8 K^2 m_W^2 - 16 Q^6 K^2 m_W^4,\displaybreak[0]\\
\displaybreak[0]\nonumber\\
N_2^{(2)} =
&- 8 m_W^4 m_H^8 - K^4 m_H^8 + 18 K^2 m_W^2 m_H^8 - 4 K^6 m_H^6 + 72 K^4 m_W^2 m_H^6 + 8 Q^2 K^4 m_H^6\displaybreak[0]\nonumber\\
&- 32 Q^2 m_W^4 m_H^6 + 16 K^2 m_W^4 m_H^6 + 96 Q^2 K^2 m_W^2 m_H^6- 6 K^8 m_H^4 + 12 K^6 m_W^2 m_H^4 - 16 Q^2 K^6 m_H^4\displaybreak[0]\nonumber\\
&- 48 (Q^4 + K^4)m_W^4 m_H^4 + 18 Q^4 K^4 m_H^4 + 96 Q^2 K^4 m_W^2 m_H^4 + 288 K^2 m_W^6 m_H^4\displaybreak[0]\nonumber\\
&+ 156 Q^4 K^2 m_W^2 m_H^4 + 112 Q^2 K^2 m_W^4 m_H^4 - 4 K^{10} m_H^2 - 48 K^8 m_W^2 m_H^2 - 20 Q^2 K^8 m_H^2\displaybreak[0]\nonumber\\
&- 32 Q^6 m_W^4 m_H^2 - 176 K^6 m_W^4 m_H^2 + 16 Q^4 K^6 m_H^2 - 72 Q^2 K^6 m_W^2 m_H^2 - 288 K^4 m_W^6 m_H^2\displaybreak[0]\nonumber\\
&+ 8 Q^6 K^4 m_H^2 + 48 Q^4 K^4 m_W^2 m_H^2 + 128 Q^2 K^4 m_W^4 m_H^2 + 96 Q^6 K^2 m_W^2 m_H^2 + 176 Q^4 K^2 m_W^4 m_H^2\displaybreak[0]\nonumber\\
&+ 576 Q^2 K^2 m_W^6 m_H^2 - K^{12} - 6 K^{10} m_W^2 + 4 Q^2 K^{10}- 8 Q^8 m_W^4 - 104 K^8 m_W^4 - 6 Q^4 K^8\displaybreak[0]\nonumber\\
&- 48 Q^2 K^8 m_W^2 - 576 K^6 m_W^6 + 4 Q^6 K^6 + 60 Q^4 K^6 m_W^2 - 16 Q^2 K^6 m_W^4 - Q^8 K^4 - 24 Q^6 K^4 m_W^2\displaybreak[0]\nonumber\\
&+ 288 Q^2 K^2 (K^2 + Q^2) m_W^6 + 18 Q^8 K^2 m_W^2+ 80 Q^6 K^2 m_W^4 + 48 Q^4 K^4 m_W^4,\displaybreak[0]\\
\displaybreak[0]\nonumber\\
N_h^{(2)} =
&- m_H^{10} + 6 m_W^2 m_H^8 + 32 m_W^4 m_H^6 + 192 m_W^6 m_H^4 - 4 (Q^2 + K^2) m_H^8 - 6 (Q^4 + K^4) m_H^6\displaybreak[0]\nonumber\\
&+ 32 (Q^2 + K^2) m_W^2 m_H^6 + 4 Q^2 K^2 m_H^6 - 4 (Q^6 + K^6) m_H^4 + 20 (Q^4 + K^4)m_W^2 m_H^4\displaybreak[0]\nonumber\\
&+ 8 Q^2 K^2(K^2 + Q^2) m_H^4 + 48 (Q^2 + K^2) m_W^4 m_H^4 + 40 Q^2 K^2 m_W^2 m_H^4 - (Q^8 + K^8)m_H^2\displaybreak[0]\nonumber\\
&- 8 (Q^6 + K^6)m_W^2 m_H^2 + 2 Q^4 K^4 m_H^2 + 16 Q^2 K^2 (K^2 + Q^2) m_W^2 m_H^2 + 96 (Q^2 + K^2) m_W^6 m_H^2 \displaybreak[0]\nonumber\\
&+ 64 Q^2 K^2 m_W^4 m_H^2 - 2 (Q^8 + K^8) m_W^2 - 16 (Q^6 + K^6) m_W^4 - 96 (Q^4 + K^4) m_W^6\displaybreak[0]\nonumber\\
&+ 4 Q^4 K^4 m_W^2 + 16 Q^2 K^2 (K^2 + Q^2) m_W^4 + 192 Q^2 K^2 m_W^6,\displaybreak[0]\\
\displaybreak[0]\nonumber\\
N_C^{(2)} =
&+ 2 m_W^2 m_H^{10} - 4 m_W^4 m_H^8 + 40 m_W^6 m_H^6 + 96 m_W^8 m_H^4 + 8 (Q^2 + K^2) m_W^2 m_H^8 + Q^2 K^2 m_H^8\displaybreak[0]\nonumber\\
&+ 6 (Q^4 + K^4) m_W^2 m_H^6 + Q^2 K^2 (K^2 + Q^2) m_H^6 - 16 (Q^2 + K^2) m_W^4 m_H^6 + 10 Q^2 K^2 m_W^2 m_H^6 \displaybreak[0]\nonumber\\
&- 6 (Q^6 + K^6) m_W^2 m_H^4 - Q^2 K^2 (K^4 + Q^4) m_H^4 - 32 (Q^4 + K^4) m_W^4 m_H^4 + 6 Q^4 K^4 m_H^4\displaybreak[0]\nonumber\\
&+ 8 Q^2 K^2 (K^2 + Q^2) m_W^2 m_H^4 + 72 (Q^2 + K^2) m_W^6 m_H^4 + 40 Q^2 K^2 m_W^4 m_H^4 - 8 (Q^8 + K^8) m_W^2 m_H^2\displaybreak[0]\nonumber\\
&- Q^2 K^2 (K^6 + Q^6) m_H^2 - 32 (Q^6 + K^6) m_W^4 m_H^2 + Q^4 K^4 (K^2 + Q^2) m_H^2 + 24 (Q^4 + K^4) m_W^6 m_H^2\displaybreak[0]\nonumber\\
&+ 20 Q^4 K^4 m_W^2 m_H^2 + 192 (Q^2 + K^2) m_W^8 m_H^2 + 2 Q^2 K^2 (Q^4 + K^4) m_W^2 m_H^2 + 64 Q^2 K^2 (Q^2 + K^2) m_W^4 m_H^2\displaybreak[0]\nonumber\\
&+ 176 Q^2 K^2 m_W^6 m_H^2 - 2 (Q^{10} + K^{10}) m_W^2 - 12 (Q^8 + K^8) m_W^4 + 4 Q^2 K^2 (K^6 + Q^6) m_W^2\displaybreak[0]\nonumber\\
&- 8 (Q^6 + K^6) m_W^6 - 2 Q^4 K^4 (K^2 + Q^2) m_W^2 + 40 Q^2 K^6 m_W^4 + 96 (Q^4 + K^4) m_W^8\displaybreak[0]\nonumber\\
&- 56 Q^4 K^4 m_W^4 + 8 Q^2 K^2 (K^2 + Q^2) m_W^6 + 40 Q^6 K^2 m_W^4 - 192 Q^2 K^2 m_W^8.\displaybreak[0]
\end{align}

\end{widetext}

\end{document}